\documentclass[a4paper, USenglish, cleveref, autoref, thm-restate]{lipics-v2021}

\pdfoutput=1 

\nolinenumbers 

\title{Delaunay Flips and Refinement for Complex Projective Structures on Surfaces}

\author{Vincent Despré}{IUF, Université de Lorraine, CNRS, LORIA, F-54000 Nancy, France \and \url{https://members.loria.fr/vincent.despre}}{vincent.despre@inria.fr}{}{}
\author{Dorian Perrot}{Université de Lorraine, CNRS, Inria, LORIA, F-54000 Nancy, France \and \url{https://members.loria.fr/DPerrot}}{https://members.loria.fr/dperrot/}{https://orcid.org/0009-0009-4230-708X}{}
\author{Marc Pouget}{Université de Lorraine, CNRS, Inria, LORIA, F-54000 Nancy, France \and \url{https://members.loria.fr/MPouget}}{marc.pouget@inria.fr}{https://orcid.org/0000-0001-8085-4134}{}

\authorrunning{V. Despré, D. Perrot and M. Pouget}

\Copyright{Vincent Despré, Dorian Perrot and Marc Pouget}



\acknowledgements{}

\hypersetup{
    colorlinks=true,
    linkcolor=blue,
    citecolor=ForestGreen,
    filecolor=magenta,
    urlcolor=cyan,
    pdftitle={Overleaf Example},
    pdfpagemode=FullScreen,
    }

\usepackage[svgnames]{xcolor}
\usepackage{calrsfs} 

\makeatletter 
	\edef\orig@output{\the\output}
	\output{\setbox\@cclv\vbox{\unvbox\@cclv\vspace{0pt plus 20pt}}\orig@output}
\makeatother 

\newcommand{\C}{\mathbb{C}}	
\newcommand{\R}{\mathbb{R}}	
\newcommand{\CP}[1][1]{\mathbb{CP}^{#1}} 
\newcommand{\idev}[1]{\widehat{\mathcal{#1}}} 

\newcommand{\anchor}{\Upsilon}
\newcommand{\tri}{\Gamma} 
\newcommand{\PSL}[1][\C]{\mathbf{PSL}(2, {#1})} 
\newcommand{\klein}{\mathbf{K}}
\DeclareMathOperator{\holo}{\textbf{hol}} 
\newcommand{\proj}{\pi}

\DeclareMathOperator{\dev}{\textbf{dev}} 
\DeclareMathOperator{\devc}{\textit{dev}} 

\renewcommand{\emph}[1]{\textit{\color{blue}#1}}

\renewcommand{\S}{S} 

\renewcommand{\tilde}{\widetilde} 
\renewcommand{\hat}{\widehat} 

\newcommand*{\EnsembleQuotient}[2]
{\ensuremath{
    #1/\!\raisebox{-.65ex}{\ensuremath{#2}}}}

\newcommand*{\LEnsembleQuotient}[2]
{\ensuremath{
	\!\raisebox{-.65ex}{\ensuremath{#2}} \backslash #1 }}

\theoremstyle{plain}
\newtheorem*{unproposition}{Proposition}

\begin{document}


\maketitle

\begin{abstract}
	Complex projective structures provide a rich geometric framework that encompasses both Euclidean and hyperbolic geometry and plays a central role in the study of hyperbolic 3-manifolds. Their geometry is governed by Möbius transformations, which preserve circles but do not preserve any metric. This makes them a natural setting for studying discrete geometry beyond the classical metric frameworks.
\\
We investigate algorithmic representations and refinements of complex projective structures on triangulated surfaces. Using cross-ratio systems, we represent these structures by finite combinatorial data and study how to refine a Delaunay triangulation while preserving the underlying projective structure exactly. The main difficulty is that, unlike in Euclidean or hyperbolic geometry, empty circumdisks need not be relatively compact in the developing image, making it unclear what conditions ensure the termination of a flip algorithm. We introduce the notion of a good Delaunay triangulation, requiring every closed circumdisk to be compact, and prove that inserting a vertex into such a triangulation, followed by edge flips, always terminates and produces another good Delaunay triangulation.
\\
We propose a refinement scheme that inserts points in all triangles simultaneously and restores the Delaunay property by flips at each step. Within this scheme, we consider two strategies for choosing the inserted point. The first, based on the Euclidean circumcenter in a fixed fundamental domain, breaks projective invariance but makes the density argument tractable: we prove that the inserted points become dense in the surface. The second is Möbius-invariant, defined intrinsically from the projective structure; experiments indicate that it behaves better, but its density remains conjectural. This yields a new notion of refinement for circle patterns in the projective setting.
\end{abstract}


\section{Introduction}
A complex projective structure on a surface $ \S $ is a geometric structure modelled on the Riemann sphere $\widehat{\C} \cong \CP$, with transition maps given by Möbius transformations. Equivalently, the universal cover $\tilde{ \S }$ admits a local homeomorphism $\dev : \tilde{ \S } \to \CP$, called a \emph{developing map}, which is equivariant with respect to a representation $\holo : \pi_1(\S) \to \mathrm{PSL}(2,\C)$, called the \emph{holonomy representation}. This geometry has a distinctive feature: although the Möbius group preserves no Riemannian metric on the sphere, it preserves the conformal class of the round metric, and hence the family of circles. Circles therefore play a fundamental role in projective geometry, much as geodesics and distances do in metric geometries. This makes circle-based constructions, and in particular Delaunay triangulations, natural tools for studying complex projective structures.
Complex projective structures are also the natural geometric structures carried by the conformal boundary of hyperbolic three-manifolds, since \(\partial_\infty \mathbb{H}^3 \cong \mathbb{CP}^1\) and \(\mathrm{Isom}^+(\mathbb{H}^3) \cong \mathrm{PSL}(2,\mathbb{C})\)~\cite{kulkarni1994canonical,Thurston_three_dim_97}.

Complex projective structures encompass several classical geometries. A flat torus, for example, carries a projective structure whose developing map is the inclusion $\C \hookrightarrow \CP$, so that its image is the sphere minus one point; its holonomy consists of translations by lattice vectors. A hyperbolic surface gives rise to a Fuchsian projective structure: its developing map identifies the universal cover with a disk bounded by a circle in $\CP$, and its holonomy is conjugate into $\PSL[\R]$. More generally, a quasi-Fuchsian group preserves two simply connected components of its domain of discontinuity, separated by its limit set, which is a quasi-circle. The quotients of these components inherit complex projective structures.

Classical geometric structures often admit concrete parametrizations. For instance, a marked flat torus can be represented as the quotient of $\C$ by the lattice generated by $1$ and $\tau = x+iy$, with $y>0$. Similarly, for a closed hyperbolic surface of genus $g \geq 2$, Fenchel--Nielsen coordinates associated with a pants decomposition provide $6g-6$ real parameters: each of the $3g-3$ curves contributes a length and a twist parameter.
In contrast, although the deformation space of marked complex projective structures on such a surface has real dimension \(12g-12\) and admits several geometric parametrizations, it still lacks a suitable combinatorial framework for performing local geometric operations. Existing descriptions, including those in terms of holomorphic quadratic differentials and measured laminations, do not directly provide such a framework. Developing discrete representations and effective algorithms for complex projective structures is therefore a natural problem. Despite the maturity of the general theory of these structures~\cite{Thurston_three_dim_97,Dumas2009Complex}, their algorithmic aspects remain comparatively less explored.

Our starting point is the encoding of complex projective structures by \emph{cross-ratio systems on a Delaunay triangulation}, following Lam~\cite{lam_quadratic_2021, lam24_pullbacksymplecticForms}.
A projective structure on a triangulated surface can be encoded by an assignment $\zeta : E \longrightarrow \C$ of cross-ratios to the edges, subject to polynomial relations at the vertices and a Delaunay condition expressed as a constraint on $\arg \zeta$. This provides finite, Möbius-invariant data for describing the projective structure.
\subparagraph*{}
Our first contribution is to turn this encoding into an explicit data structure and to explain how to recover the developing map and its holonomy representation from it, once a normalization of the developing map has been chosen. More precisely, we fix the images in $\CP$ of the three vertices of one triangle. Provided these images are distinct, this choice determines a unique normalization of the developing map, which we call an \emph{anchor}, and hence determines a specific holonomy representation.

A natural question is whether one can compute a Delaunay triangulation starting from an arbitrary triangulation equipped with its cross-ratio data. As in the work of Despré, Schlenker and Teillaud~\cite{despre_flipping_2020}, a flip algorithm is a natural way to address this problem since we need a local algorithm. Indeed, the developing map is defined on the universal cover $\tilde \S$, the relevant Delaunay triangulation is a triangulation of an infinite configuration of developed points.
In the Euclidean and hyperbolic settings, termination arguments for such algorithms rely on compactness properties of the underlying geometry. For a general complex projective structure, this compactness is no longer automatic: an empty disk may fail to be relatively compact in the image of the developing map, for instance by approaching its boundary. This prevents us from directly applying the usual termination arguments. To address this issue, we introduce the notion of a \emph{good Delaunay triangulation} (Definition~\ref{def:good DL}).
\subparagraph*{}
We now describe the setting for our second contribution. Let $\tri$ be a good Delaunay triangulation of $\S$, and let $P$ be a set of points which will be inserted into triangles of $\tri$. We denote by $\tri_P$ the resulting triangulation. For each $p \in P$ inserted in a triangle $T$, the cross-ratios associated with the new edges are determined in the development: we choose a lift $\tilde T$ of $T$ and a lift $\tilde p$ of $p$ lying in the circumdisk of the developed triangle $\dev(\tilde T)$. Starting from the resulting triangulation and cross-ratio data, we apply the flip algorithm to restore the Delaunay condition (Theorem~\ref{thm flip algo terminates}) and ensure that it is a good Delaunay triangulation (Proposition~\ref{prop flip algo is good DL}).
This result can be compared with the termination theorem of Despré, Schlenker and Teillaud~\cite{despre_flipping_2020}, who consider geometric triangulations of hyperbolic surfaces. In their setting, the hyperbolic metric provides the compactness properties needed in the proof. In ours, there is no underlying metric, and the notion of a geometric triangulation has no direct analogue. We replace that hypothesis with the requirement that the initial triangulation be good, which provides the compactness needed for our argument. Thus, our result removes the geometricity assumption while introducing the goodness condition.
\subparagraph*{}
We also study the density of the points inserted by repeated refinement. The relevant notion is topological density in $S$ since we do not have access to a metric and we want the set of inserted points to become dense in the surface. This is an intrinsic property, independent of the choice of developing map or fundamental domain. Our first refinement strategy fixes a fundamental domain and a developing map, and inserts the Euclidean circumcenter of each developed triangle. This choice is not projectively invariant, since it depends on the chosen affine coordinate on $\CP$. It does, however, provide a well-defined and computable insertion rule for which we can control the developed diameters and prove density of the inserted points on $S$ (Theorem~\ref{thm:Refinement Density}).

\begin{figure}[!ht]
	\centering
	\includegraphics[scale=1, page=14]{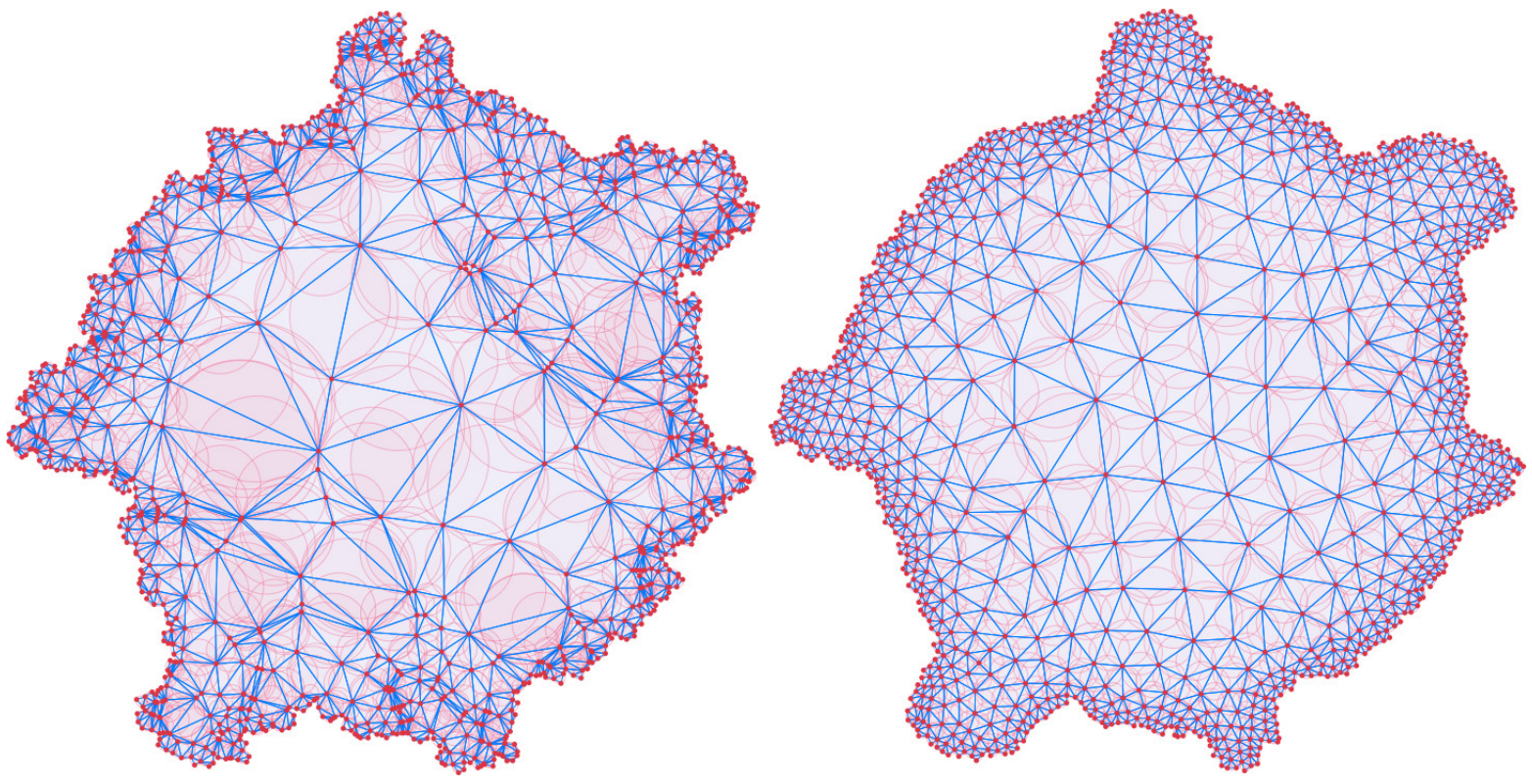}
	\caption{First (left) and second (right) refinement strategies after three iterations, applied to the same input.}
	\label{fig:turtle intro}
\end{figure}

We also consider a second refinement strategy that is Möbius-invariant: the inserted point is defined intrinsically from the projective structure, without choosing a fundamental domain or a developing map. This alternative is conceptually more natural, and our experiments suggest that it performs better in practice (Figure~\ref{fig:turtle intro} and~\ref{fig:refinement algo}). We do not currently have a proof that it produces a dense set of points, however, and we formulate this as a conjecture.

Our refinement procedure is related to the circle-packing approach to discrete conformal geometry, and in particular to the hexagonal refinement scheme studied by Bowers and Stephenson~\cite{bowers2004uniformizing}. In their work, a triangulation associated with a dessin is successively refined by hexagonal subdivision: each triangle is divided into four smaller triangles. A new circle packing is then constructed for each refined triangulation.
Our setting is different in an important respect. We refine the triangulation while preserving the underlying $\CP$-structure exactly. The insertion step changes the combinatorics, and the subsequent edge flips restore the Delaunay condition without changing the projective structure.
In this sense, our work brings the circle-pattern refinement paradigm into the projective setting.

\subparagraph{}
The article is organized as follows. Section~\ref{sec2 background} reviews the encoding by cross-ratio systems and the Delaunay condition. Section~\ref{sec:dev hol} presents the algorithm for computing the developing map and holonomy. Section~\ref{sec4 DL tri on CP1} introduces the insertion and flip procedure and proves its termination. Finally, Section~\ref{sec Refinement of DL triangulation} studies density and presents the two refinement strategies.

\section{Background and notation}\label{sec2 background}
\subsection{Circles and disks on the Riemann sphere $\CP$}

Consider the one-point compactification of the complex plane, $\widehat{\C} := \C \cup{ \infty }$. We equip this space with the one-point compactification topology: its open sets are the open subsets of $\C$ and the sets of the form ${\infty} \cup (\C \setminus K)$, where $K$ is a compact subset of $\C$.
By stereographic projection, $\widehat{\C}$ is homeomorphic to the 2-sphere $S^2$, with $\infty$ corresponding to the north pole. This space is called the Riemann sphere and is denoted by $\CP$.

Circles on the sphere can be defined without reference to a metric: viewing $S^2$ as embedded in $\mathbb{R}^3$, they are intersections of the sphere with planes. Under stereographic projection, these circles correspond to either circles or lines in $\widehat{\C}$, where lines are regarded as circles passing through $\infty$.
In particular, three distinct points $A,B,C$ on the Riemann sphere determine a unique circumcircle. We regard the triangle $ABC$ as one of the two disks bounded by this circumcircle, with the choice of disk determined by the orientation of the ordered triple $(A,B,C)$. The interior of the triangle $ABC$ is the disk selected by the positive orientation of $(A,B,C)$. This viewpoint allows us to work with triangulations of $\CP$ using circle patterns.
\\
An important quantity for the remainder of the paper is the \emph{cross ratio}~\cite{audin_geometrie_2006} on $\widehat{\C}$. Given four pairwise distinct points $z_1,z_2,z_3,z_4$ in $\widehat{\C}$, their cross-ratio is defined as follows
\[ [z_1,z_2,z_3,z,_4] := \frac{(z_4 - z_2)(z_3 - z_1)}{(z_4 - z_1)(z_3 - z_2)}. \]
Cross ratios are invariant under complex projective transformations of $\widehat{\C}$, namely Möbius transformations. A Möbius transformation is a map of the form $ z \mapsto \frac{az + b}{cz + d},$
where $a,b,c,d \in \C$ satisfy $ad - bc \neq 0$.
The group of Möbius transformations is naturally identified with $\PSL$. Möbius transformations are conformal, preserve orientation, and leave cross ratios invariant. Moreover, their action on $\widehat{\C}$ is sharply 3-transitive: given any two ordered triples of pairwise distinct points, there is a unique Möbius transformation mapping the first triple to the second.

\subsection{Surfaces, universal covers and fundamental groups}

Throughout, $S$ denotes a closed, oriented, connected surface of genus $g \geq 0$. The reader may keep in mind the two running examples of the torus ($g=1$) and a surface of genus $g \geq 2$; the sphere ($g=0$) is excluded in most of what follows, since it admits no hyperbolic structure and its projective structures are all uniformizable.

The \emph{universal cover} of $S$ is a simply connected surface $\widetilde{S}$ together with a covering map $\pi : \widetilde{S} \to S$ such that every point of $S$ has a neighbourhood whose preimage is a disjoint union of copies of that neighbourhood, each mapped homeomorphically onto it. Intuitively, $\widetilde{S}$ is obtained by unrolling $S$ so that every loop becomes an arc with distinct endpoints. The universal cover is unique up to homeomorphism.

The \emph{fundamental group} $\pi_1(S)$ is the group of homotopy classes of loops in $S$ based at a fixed point. Equivalently, it is the group of deck transformations of the universal cover, i.e.\ the homeomorphisms $\gamma : \widetilde{S} \to \widetilde{S}$ such that $\pi \circ \gamma = \pi$. This second description is the one we use: an element of $\pi_1(S)$ acts on $\widetilde{S}$ by moving each point to another point lying over the same point of $S$, and the quotient of $\widetilde{S}$ by this action recovers $S$. For further background about the fundamental group and universal covers, see~\cite{hatcher, massey}.

These two objects are purely topological: $\widetilde{S}$ is defined up to homeomorphisms and does not depend on any geometric structure on $S$. A geometric structure is additional data, and it is encoded by a map from $\widetilde{S}$ into a model space. In this article, the model space is the Riemann sphere $\mathbb{CP}^1$, and the encoding map is the developing map $\dev : \widetilde{S} \to \mathbb{CP}^1$. We denote by $\widehat{S} = \dev(\widetilde{S})$ its image, so that $\dev$ is a map from $\widetilde{S}$ onto $\widehat{S} \subset \mathbb{CP}^1$.

The distinction between $\widetilde{S}$ and $\widehat{S}$ is essential, we use a hat $\widehat{\bullet}$ for objects lying on $\CP$ and a $\tilde{\bullet}$ for those lying on $\tilde{S}$. For the torus, $\widetilde{S}$ is homeomorphic to $\mathbb{R}^2$ as a topological space, independently of any geometric structure. The geometric content, however, is carried by the developing map: for a flat torus, $\dev$ sends $\widetilde{S}$ onto $\mathbb{C} \cong \mathbb{CP}^1 \setminus \{\infty\}$, so that $\widehat{S} = \mathbb{C}$, and the deck transformations act by translations of the lattice. Two different flat structures on the same topological torus share the same $\widetilde{S}$ but have different developing maps.

The developing map alone does not capture the whole geometric structure: it describes the local geometry of $\widetilde{S}$, but not how the deck transformations of $\pi_1(S)$ act on it. This action is encoded by the \emph{holonomy representation} $\holo : \pi_1(S) \to \mathrm{PSL}(2,\mathbb{C})$, which is defined by the equivariance relation $\dev(\gamma \cdot x) = \holo(\gamma) \cdot \dev(x)$ for every $\gamma \in \pi_1(S)$ and every $x \in \widetilde{S}$. In words: moving a point in $\widetilde{S}$ by a deck transformation corresponds, in the geometric realization $\widehat{S}$, to applying the Möbius transformation $\holo(\gamma)$. The holonomy therefore fixes the geometric realization of a topological object, just as the developing map does, but at the level of the group action rather than at the level of points.

The pair $(\dev, \holo)$ is unique up to conjugacy by $\mathrm{PSL}(2,\mathbb{C})$: if $(\dev', \holo')$ is another pair satisfying the same equivariance relation, there exists $g \in \mathrm{PSL}(2,\mathbb{C})$ such that $\dev' = g \circ \dev$ and $\holo' = g \circ \holo \circ g^{-1}$. This is the precise sense in which the geometric realization is defined only up to Möbius transformation.

\subsection{Discrete $\CP$-structure}
A closed surface can be described combinatorially by a finite cell decomposition. Concretely, a \emph{cellularly embedded graph} on $S$ is a graph $G = (V,E)$ embedded in $S$ so that each connected component of $S \setminus G$ is homeomorphic to an open disk; these components are the \emph{faces} of the embedding, a triangulation being the special case where every face is bounded by exactly three edges. It determines $S$ up to homeomorphism: conversely, every closed surface admits a triangulation.
A \emph{combinatorial map}~\cite{singerman, Mohar_Thomassen} encodes a cellularly embedded graph by recording, for each vertex, the cyclic order of the edges incident to it.
Lam~\cite{lam_quadratic_2021, lam24_pullbacksymplecticForms} proposed a way to encode the geometry of the surface directly on a triangulation as follows. A \emph{discrete $\CP$-structure} is a couple $(\tri, \zeta)$
where $\tri = (V,E)$ is a combinatorial map whose all faces are triangles and such that $\tri$ can be embedded on a surface $\S$, and $\zeta : E \rightarrow \C$ is a decoration called a \emph{cross ratio system} such that the following conditions hold.
\begin{itemize}
	\item For each vertex $v$ of $V$, denote the edges connected to $v$ in counterclockwise order by $e_0, \ldots, e_n$, then
\begin{minipage}{0.3\textwidth}
	\begin{equation}\label{cdt:branching point}
		\sum_{k=0}^n \arg(\zeta(e_k)) = 2\pi
	\end{equation}
\end{minipage}
\begin{minipage}{0.4\textwidth}
	\begin{equation}\label{cdt:holo triviale}
		\prod_{k=0}^n \begin{pmatrix} \zeta(e_k) & 1 \\ 0 & 1 \end{pmatrix} = \begin{pmatrix} 1 & 0 \\ 0 & 1 \end{pmatrix}
	\end{equation}
\end{minipage}
\end{itemize}
The occurrence of branching points is prevented by condition~(\ref{cdt:branching point}). The condition~(\ref{cdt:holo triviale}) ensures that the holonomy around each vertex under the gluing construction, which is introduced subsequently, is the identity. In particular, the condition~(\ref{cdt:holo triviale}) is equivalent to the following two conditions.

\begin{itemize}
		\item For each vertex $v$ of $V$, the product of $\zeta(e)$ for $e$ connected to 	$v$ is $1$. In other words,
			\begin{equation}\label{cdt:produit=1}
				\forall v \in V, \quad \prod_{e \ni v} \zeta(e) = 1.
			\end{equation}
		\item For each vertex $v$ of $V$, denote the edges connected to $v$ in counterclockwise order by $e_0, \ldots, e_n$, then
			\begin{equation}\label{cdt:sum of prod=0}
				\sum_{k=0}^n \prod_{i=0}^k \zeta(e_i) = 0.
			\end{equation}
			Due to the condition~(\ref{cdt:produit=1}), the term on the left-hand side is independent of the choice of $e_0$ among the edges connected to $v$.
\end{itemize}

A cross ratio system is said to be \emph{Delaunay} if for each vertex $e \in V$ we have $\arg( \zeta(e)) \in [0, \pi )$. This condition is the same as the classical one which states that a triangulation is Delaunay if the circumcircle of each triangle does not contain any other vertex of the triangulation, see~\cite[Prop~2.5]{lam_quadratic_2021}.

\section{Discrete developing map and holonomy}\label{sec:dev hol}
\subsection{Fixing a developing map}

To obtain a complete data structure, we introduce the notion of an \emph{anchored discrete $\mathbb{CP}^1$-structure} $(\tri, \zeta, \anchor)$, following an idea of Dubois et al.~\cite{ddkt-2022}. The anchor is a pair $(T_0, \varphi_0)$, where $T_0$ is a non-degenerate triangle of $\tri$ and $\varphi_0$ assigns to each vertex of $T_0$ a point of $\mathbb{CP}^1$. Recall from Section~\ref{sec2 background} that the pair $(\dev, \holo)$ is defined only up to conjugacy by $\mathrm{PSL}(2,\mathbb{C})$. The anchor selects a representative in this conjugacy class: since $T_0$ is non-degenerate, prescribing the images of its three vertices determines a unique Möbius transformation, and hence a unique developing map $\dev$ whose restriction to $T_0$ agrees with $\varphi_0$. In this sense, the anchor breaks the $\mathrm{PSL}(2,\mathbb{C})$-ambiguity and pins down a canonical representative of the geometric realization. Notice that in practice, we work with the image $\widehat{S} = \dev(\widetilde{S})$ rather than with $\widetilde{S}$ itself, identifying each point of $\widetilde{S}$ with its image in $\widehat{S}$.

The anchor also provides a constructive way to explore $\mathbb{CP}^1$: starting from the anchored triangle, we reconstruct a portion of $\widehat{S}$ by applying cross-ratios. Indeed, given three distinct points and a cross-ratio, the fourth point of the associated quadrilateral is uniquely determined. Iterating this procedure generates an infinite set of points, which we prove coincides with the developed vertices of $\tri$ for the developing map fixed by the anchor. The proof is given in Appendix~\ref{app:ddm}.

To go from a set of points to a two-dimensional object, we necessarily have to use the circumdisks of the triangles of $\widehat{\tri}$, since geodesics are not available in $\mathbb{CP}^1$. In the Euclidean and hyperbolic cases, the Delaunay condition on $\widehat{\tri}$ is sufficient to ensure that its circumdisks do not reach the boundary of $\widehat{S} = \dev(\widetilde{S})$. Since this condition is no longer sufficient, we introduce the notion of a \emph{good Delaunay triangulation}.

\begin{definition}\label{def:good DL}
Let $(\tri, \zeta, \anchor)$ be an anchored discrete $\mathbb{CP}^1$-structure on $S$. We say that $\tri$ is a good triangulation if, for every closed circumdisk $\widehat{D}$ in $\mathbb{CP}^1$ of a triangle of $\widehat{\tri}$, there exists a connected closed subset $\tilde{D} \subset \tilde{S}$ such that the restriction $\dev|_{\tilde{D}}: \tilde{D} \to \widehat{D}$ is a homeomorphism.
\end{definition}

This definition becomes simpler when $S$ has a quasi-Fuchsian $\mathbb{CP}^1$-structure, i.e., when $\dev$ is injective. In this case, it is sufficient to require that $\hat{D}$ be included in $\widehat{S}$. Additionally, having a good triangulation implies that the union of the circumdisks of $\widehat{\tri}$ coincides exactly with $\widehat{S}$. In the general case, this assertion should be understood locally.

\subsection{Computing the holonomy of an anchored discrete $\mathbb{CP}^1$-structure}

Let $(\tri, \zeta, \anchor)$ be an anchored discrete $\mathbb{CP}^1$-structure on $S$. We now explain how to compute the holonomy representation $\holo : \pi_1(S) \to \mathrm{PSL}(2,\mathbb{C})$ associated with the developing map $\dev$, fixed by the anchor.

We first compute a set of loops in the dual graph of $\tri$, based at the triangle $T_0$ of $\anchor$, that generate $\pi_1(S)$. We use the classical tree-cotree strategy: we compute a spanning tree $T$ of the primal graph (the 1-skeleton of $\tri$), and a spanning tree $T^*$ of the dual graph that is disjoint from $T$. By Euler's formula, the set of edges not covered by $T \cup T^*$ has cardinality $2g$, where $g$ is the genus of $S$. Each such leftover edge $e$ defines a loop in the dual graph based at $T_0$, obtained by going from $T_0$ to one endpoint of $e^*$ through $T^*$, crossing $e$, and returning through $T^*$ to $T_0$. These $2g$ loops generate $\pi_1(S)$. This construction is standard; see Eppstein~\cite{eppstein2002} for the dynamic version and Colin de Verdière's course notes~\cite{ColinMPRI2021}
for a detailed exposition.

For each generator loop $\gamma$, we compute the associated Möbius transformation by composing the cross-ratios along the sequence of dual edges traversed by $\gamma$. Concretely, traversing a dual edge $e^*$ from a triangle $T$ to an adjacent triangle $T'$ corresponds to applying the Möbius transformation encoded by the cross-ratio $\zeta(e)$; this transformation maps the developed image of $T$ to the developed image of $T'$. Composing these transformations along the entire loop yields an element $\holo(\gamma) \in \mathrm{PSL}(2,\mathbb{C})$, which is the holonomy of $\gamma$. Since the anchor fixes the developed image of $T_0$, the composition is well-defined and depends only on the homotopy class of $\gamma$.

The $2g$ generators obtained by the tree-cotree construction satisfy a single relation, which can be read directly from the combinatorics. Cutting the surface along the generator loops yields a polygon whose boundary is a cyclic word in the generators. This cyclic word is trivial giving a relation satisfied by the holonomy representation, since it reflects the triviality of the holonomy around the boundary of a fundamental domain.

\section{Delaunay triangulation on a $\CP$-structure}\label{sec4 DL tri on CP1}

Let $(\tri, \zeta, \anchor)$ be an anchored $\CP$-structure on $\S$, and let $\dev$ be the developing map fixed by the anchor.
Let $\klein$ denote the image of the associated holonomy representation. It acts properly discontinuously on $\widehat{\tri}$; that is, for every compact set $\widehat{X} \subseteq \widehat{\tri}$, the set of $\gamma \in \klein$ such that $\gamma \cdot \widehat{X} \cap \widehat{X} \neq \emptyset$ is finite.
For the sake of clarity in what follows, we assume that $\dev$ is injective, i.e., that the $\CP$-structure is quasi-Fuchsian.

\subsection{Delaunay triangulation}

Recall that a cross ratio system is Delaunay if $\arg(\zeta(e)) \in [0,\pi)$ for every edge $e$. Equivalently, $\widehat{\tri}$ is a Delaunay triangulation in the usual sense: the circumdisk of each triangle contains no other vertex of the triangulation. Since orientation-preserving Möbius transformations preserve circumdisks, this property is independent of the choice of discrete developing map and hence well-defined.
\\
Let $v_1v_2v_3$ and $v_2v_1v_4$ be adjacent triangles sharing the edge $e := v_1v_2$. Flipping $e$ replaces it and these two triangles with the edge $v_3v_4$ and the triangles $v_3v_4v_2$ and $v_4v_3v_1$. The flip is called \emph{Delaunay} if the circumdisk of $v_3v_4v_2$ does not contain $v_1$ and that of $v_1v_4v_2$ does not contain $v_3$. In this case, $e$ is called \emph{Delaunay flippable}.
\\
A standard algorithm for computing a Delaunay triangulation is the flip algorithm: starting from an arbitrary triangulation, it repeatedly performs Delaunay flips until no flippable edge remains. See~\cite[Sec.~9.1]{de_berg_computational_2008} for triangulations in the Euclidean plane, and~\cite{cgal:ddpt-thss-25b,despre_flipping_2020} for triangulations on the torus and hyperbolic surfaces.

\subsection{Flip algorithm on a $\CP$-structure}

Suppose that $\tri$ is a good Delaunay triangulation. Let us insert a set of points $P$ into $\tri$ such that there is at most one point inserted per face. For every point $p \in P$, consider a representative point $\widehat{p}$ of $p$ in $\dev(\tilde{S})$. The triangulation $\tri_P$, obtained from $\tri$ by subdividing the faces containing a point of $P$ into three faces, will generally no longer be a good Delaunay triangulation. The remainder of this section is devoted to proving that the flip algorithm applied to $\tri_P$ terminates and computes a good Delaunay triangulation.
We first establish two loop invariants (Corollary~\ref{cor P1 P2 loop invariants}). We then show that the edges flipped by the algorithm cannot be arbitrarily long, which implies termination (Theorem~\ref{thm flip algo terminates}). Finally, we prove that the resulting triangulation is a good Delaunay triangulation (Proposition~\ref{prop flip algo is good DL}).
We also prove in Section~\ref{sec:after-flip} that flipping preserves the  discrete $\CP$-structure.

\subparagraph*{}
Let us introduce the $\tri$-emptiness property for a region or an edge.
\begin{itemize}
	\item A region of $\CP$ is \emph{${\tri}$-empty} if it contains no vertices of $\widehat{\tri}$.
	\item An edge of a triangulation in $\CP$ is \emph{${\tri}$-empty} if there exists a ${\tri}$-empty open disk in $\CP$ whose boundary contains its endpoints.
\end{itemize}
We then introduce the properties $(\textnormal{P}_\tri 1)$ and $(\textnormal{P}_\tri 2)$:
\begin{itemize}
	\item A triangulation $\tri'$ {\color{blue}\textit{satisfies} $(\textnormal{P}_\tri 1)$} if the intersection of the circumdisks of any two triangles in $\widehat{\tri'}$ sharing a common edge is $\tri$-empty.
	\item A triangulation $\tri'$ {\color{blue}\textit{satisfies} $(\textnormal{P}_\tri 2)$} if every edge of $\widehat  {\tri'}$ is ${\tri}$-empty.
\end{itemize}

Since $\widehat{\tri}$ is $\klein$-invariant, $\tri$-emptiness is preserved under the action of $\klein$. In particular, the properties $(\textnormal{P}_\tri 1)$ and $(\textnormal{P}_\tri 2)$ are independent of the anchor chosen to define the discrete developing map. The proofs of the following may seem straightforward, but are technical. For completeness, the details are in Appendix~\ref{ann:proofs sec4}.

\begin{proposition}\label{prop:GP satisfies P1 P2}
The triangulation $\tri_P$ satisfies $(\textnormal{P}_\tri 1)$ and $(\textnormal{P}_\tri 2)$.
\end{proposition}

\begin{proposition}\label{prop P1,2 after DL flip}
Let $\tri'$ be a triangulation satisfying $(\textnormal{P}_\tri 1)$, $(\textnormal{P}_\tri 2)$, and such that every open faces of $\widehat{\tri'}$ are $\tri$-empty. Let $\tri_f'$ be a triangulation obtained from $\tri'$ by a Delaunay flip, then $\tri_f'$ satisfies $(\textnormal{P}_\tri 1)$ and $(\textnormal{P}_\tri 2)$.
\end{proposition}

Since $\tri$ is a Delaunay triangulation, it follows that every open face of $\widehat{\tri_P}$ is $\tri$-empty. Moreover, this property is invariant under an edge flip. We therefore deduce the following from Proposition~\ref{prop:GP satisfies P1 P2} and Proposition~\ref{prop P1,2 after DL flip}:
\begin{corollary}\label{cor P1 P2 loop invariants}
	The properties $(\textnormal{P}_\tri 1)$ and $(\textnormal{P}_\tri 2)$ are loop invariants of the flip algorithm for the input $\tri_P$.
\end{corollary}

We state the following theorem here for consistency, although its proof is deferred until after we introduce  notation and Lemmas~\ref{lem:E,F union finite disks} and~\ref{lem:F anneau topologique} proved in  Appendix~\ref{ann:proofs sec4}.

\begin{figure}[!ht]
	\centering
	\includegraphics[scale=1, page=9]{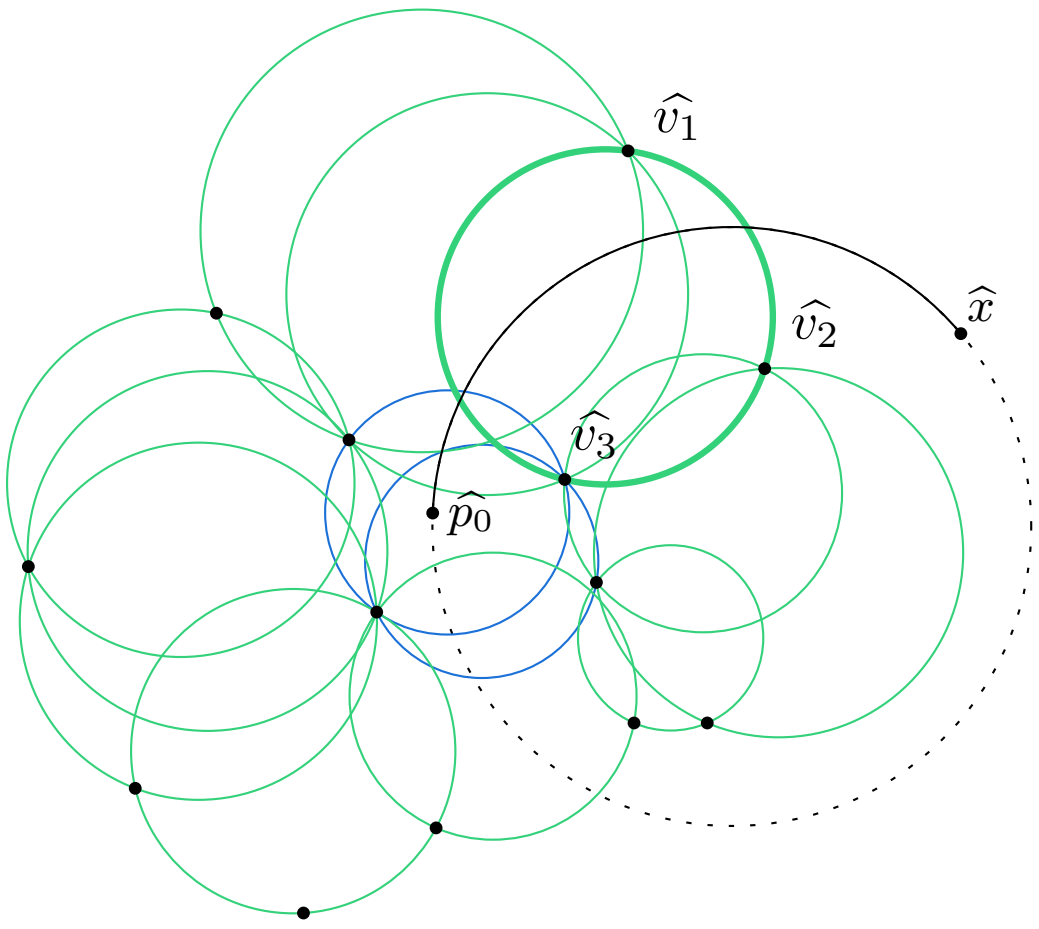}
	\caption{Illustration for the proof of Theorem~\ref{thm flip algo terminates}. The sets $\idev{N}(p)$ and $\idev{N}^+(p)$ are represented in blue and green respectively.}
	\label{fig:termination of flip algo}
\end{figure}

\begin{theorem}\label{thm flip algo terminates}
	The flip algorithm applied to $\tri_P$ terminates.
\end{theorem}
The idea of the proof is to associate with each $p \in P\) two connected regions $\idev{N}(p)\) and $\idev{N}^+(p)\) (Figure~\ref{fig:termination of flip algo}), both containing only finitely many vertices and surrounding a representative point $\widehat{p}\). We define a notion of neighborhood
$
\idev{N}(p) := \bigcup_{\widehat{p} \in \widehat{D}_{ijk}} \widehat{D}_{ijk},
\)
where the union ranges over all closed circumdisks of $\widehat{\tri}\) containing $\widehat{p}\), and an extended neighborhood
$
\idev{N}^+(p) := \bigcup_{\widehat{D}_{ijk} \cap \idev{N}(p) \neq \emptyset} \widehat{D}_{ijk},
\)
where the union ranges over all closed circumdisks of $\widehat{\tri}\) intersecting $\idev{N}(p)\). Since $\tri\) is a good Delaunay triangulation, both $\idev{N}(p)\) and $\idev{N}^+(p)\) are compact.

We then show that $\idev{N}^+(p)\) contains the boundary of $\idev{N}(p)\), and that any $\tri\)-empty disk having $\widehat{p}\) on its boundary is contained in $\idev{N}(p) \cup \idev{N}^+(p)\). The desired statement then follows from Corollary~\ref{cor P1 P2 loop invariants}.

\begin{lemma}\label{lem:E,F union finite disks}
The sets $\idev{N}(p)$ and $\idev{N}^+(p)$ are finite unions of circumdisks.
\end{lemma}

\begin{lemma}\label{lem:F anneau topologique}
The boundary of $\idev{N}(p)$ is contained in $\idev{N}^+(p)$.
\end{lemma}

\begin{proposition}\label{prop in E(p) u G(p)}
	Let $\widehat{x}$ be a point in $\widehat{\C}-\left(\idev{N}(p) \cup \idev{N}^+(p)\right)$. Any disk which boundary passes through $\widehat{p}$ and $\widehat{x}$ is not $\tri$-empty, i.e., contains a vertex of $\widehat{\tri}$.
\end{proposition}

\begin{proof}
Let $\widehat{D}$ be a circumdisk such that its boundary $\partial \widehat{D}$ contains $\widehat{p}$ and $\widehat{x}$, see Figure~\ref{fig:termination of flip algo}. Since $\widehat{p} \in \idev{N}(p)$, the two circular arcs of $\partial \widehat{D}$ from $\widehat{p}$ to $\widehat{x}$ intersects $\idev{N}(p)$, and therefore intersects $\idev{N}^+(p)$ by Lemma~\ref{lem:F anneau topologique}. Denote one of them $\angle \widehat{p} \widehat{x}$. There exists a triangle $\widehat{v_1} \widehat{v_2} \widehat{v_3}$, and its circumdisk $\widehat{D}_{123}$, in $\tri$ such that the circular arc from $\widehat{v_1}$ to $\widehat{v_2}$ of $\partial \widehat{D}_{123}$ is a part of $\partial \idev{N}^+(p)$ and intersects $\angle \widehat{p} \widehat{x}$, because $\widehat{x} \not \in \left( \idev{N}(p) \cup \idev{N}^+(p) \right)$.
Moreover, since $\widehat{p} \in \idev{N}(p)$, the other circular arc from $\widehat{v_1}$ to $\widehat{v_2}$ (the one containing $\widehat{v_3}$) also intersects $\angle \widehat{p} \widehat{x}$. Hence, $\widehat{D}$ necessarily contains $\widehat{v_1}$ or $\widehat{v_2}$, and is therefore not $\tri$-empty.
\end{proof}

\begin{proof}[Proof of Theorem~\ref{thm flip algo terminates}]
First, the flip algorithm only flips edges for which the resulting edge connects a translate of a point $\widehat{p}$, for $p \in P$, to another vertex of $\widehat{\tri_P}$. In fact, the flip algorithm only performs Delaunay flips. Hence, a Delaunay flippable edge $\widehat{e}$ is not empty, i.e., there is no empty disk whose boundary contains $\widehat{e}$. However, Corollay~\ref{cor P1 P2 loop invariants} implies that $\widehat{e}$ is $\tri$-empty. Then, the union of the two circumdisks of the triangles adjacent to $\widehat{e}$ contains a translate $\widehat{p}$ of a point $p \in P$. By $\klein$-invariance of the triangulation, we can assume that one of these translates is exactly $\widehat{p}$.

Second, the resulting edge after a Delaunay flip is contained in $\idev{N}(p) \cup \idev{N}^+(p)$. If this were not the case, by Proposition~\ref{prop in E(p) u G(p)}, every disk circumscribing that edge would fail to be $\tri$-empty. In particular, that edge would not satisfy $(\textnormal{P}_\tri 2)$, which is impossible by Corollary~\ref{cor P1 P2 loop invariants}.

Finally, there are only finitely many vertices of $\widehat{\tri_P}$ in $\idev{N}(p) \cup \idev{N}^+(p)$ for every $p \in P$. In fact, by Lemma~\ref{lem:E,F union finite disks}, the set $\idev{N}(p) \cup \idev{N}^+(p)$ is a finite union of circumdisks of $\widehat{\tri}$. Moreover, since $ \idev{N}(p) \cup \idev{N}^+(p)$ is compact, we deduce that only finitely many translates of representative points of $P$ are contained in $\idev{N}(p) \cup \idev{N}^+(p)$.

From the above, we deduce that there are only finitely many possible Delaunay flips in the triangulation $\tri_P$, and therefore the flip algorithm terminates.
\end{proof}

\begin{proposition}\label{prop flip algo is good DL}
	The output of the flip algorithm applied to $\tri_P$ is also a good Delaunay triangulation.
\end{proposition}

\begin{proof}
By Theorem~\ref{thm flip algo terminates}, the flip algorithm applied to $\tri_P$ terminates. The resulting triangulation is therefore Delaunay. Let $\widehat{D}$ be a circumdisk of this triangulation. Either $\widehat{D}$ is also a circumdisk of a triangle in $\tri$, in which case it is compact since $\tri$ is a good Delaunay triangulation. Otherwise, a translate of $\widehat{D}$ has a representative point $\widehat{p}$ on its boundary, for some $p\in P$. Since $\widehat{D}$ is empty, from Proposition~\ref{prop in E(p) u G(p)}, we deduce that $\widehat{D}$ is contained in $\idev{N}(p) \cup \idev{N}^+(p)$ which is compact. Hence, $\widehat{D}$ is compact, and the triangulation obtained after the flip algorithm is a good Delaunay triangulation.
\end{proof}

\section{Refinement of Delaunay triangulation}\label{sec Refinement of DL triangulation}

The purpose of this section is to describe a method for inserting points and refining a good Delaunay triangulation.  To this end, we follow an approach similar to the one used in the hyperbolic case to compute an $\varepsilon$-net~\cite{delecroix2026}: we construct an analogue of a fundamental domain and prove that the vertex set contains, after sufficiently many insertions, a subset that forms an $\varepsilon$-covering for every positive $\varepsilon$.

\subsection{Fundamental domain}

Given a discrete $\mathbb{CP}^1\)-structure $(\tri, \zeta, \anchor)\), we need a notion of \emph{fundamental domain $\idev{F}\)} of $\tri\) in $\mathbb{CP}^1\). Since the edges of $\tri\) have no geodesic representatives, $\idev{F}\) cannot be a fundamental domain in the usual sense. We define $\idev{F}\) as the union of the closed circumdisks of the anchored triangle $\widehat{T_0}\) and of all triangles $\widehat{T}\) in $\widehat{\tri}\) such that the dual path joining $\widehat{T_0}\) to $\widehat{T}\) corresponds to the edges of a spanning cotree of $\tri\) rooted at $T_0\). Changing the anchor or the associated cotree yields another fundamental domain. Since the cotree is spanning, every triangle of $\tri\) has a unique representative in $\idev{F}\). However, a point of $\idev{F}\) may have some of its translates lying in $\idev{F}\) as well, so $\idev{F}\) is a fundamental domain only by abuse of language.

\begin{figure}[!ht]
	\centering
	\includegraphics[scale=1, page=12]{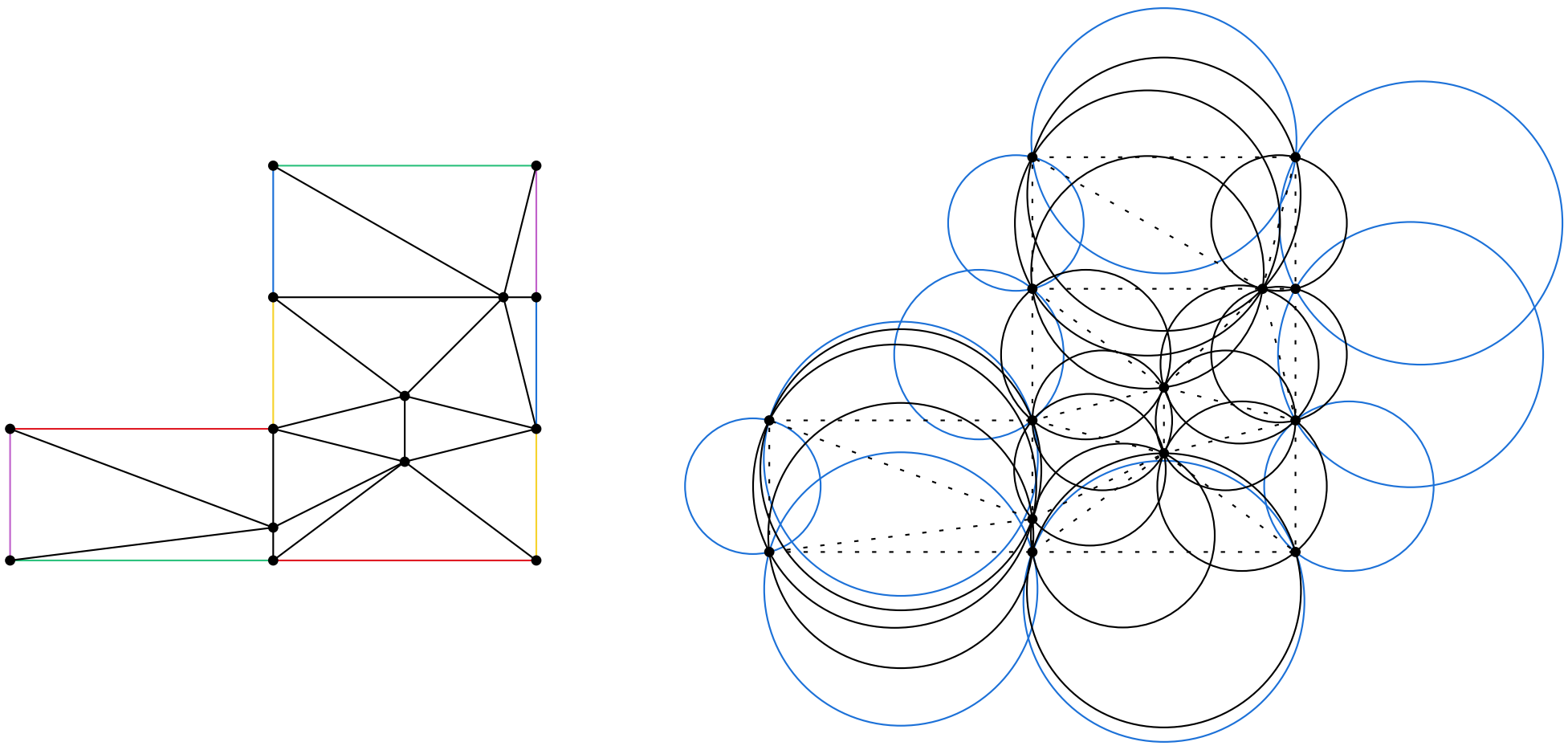}
	\caption{On the left: a Delaunay triangulation as a combinatorial map. On the right: an associated fundamental domain  in black, and its extended fundamental domain in black and blue.}
	\label{fig:extended fmd}
\end{figure}

For an edge $\widehat{e} \in \widehat{\tri}$, denote by $\widehat{D_1}(\widehat{e})$, $\widehat{D_2}(\widehat{e})$ the two closed circumdisks of the adjacent triangles to $\widehat{e}$. We then define the  \emph{ extended fundamental domain} of a fundamental domain $\idev{F}$ (see Figure~\ref{fig:extended fmd}), denoted \emph{$\idev{F}^+$}, by
	$ \idev{F}^+ := \bigcup_{\widehat{e} \in \idev{F}} \widehat{D_1}(\widehat{e}) \cup \widehat{D_2}(\widehat{e}). \)
$\idev{F}$ and $\idev{F}^+$ are connected by construction and compact since $\tri$ is a good Delaunay triangulation. The next lemma shows, in our particular setting, the classical property that Delaunay open circumdisks are somehow maximal as empty disks. We then obtain a corollary that justify the introduction of $\idev{F}^+$.

\begin{lemma}\label{lem:empty disk in two disks}
Let $\idev{D}$ be a $\tri$-empty disk. Then $\idev{D}$ is contained in the union of the circumdisks of two triangles in the Delaunay triangulation $\tri$ that share a common edge.
\end{lemma}

\begin{figure}[!ht]
	\centering
	\includegraphics[scale=1, page=11]{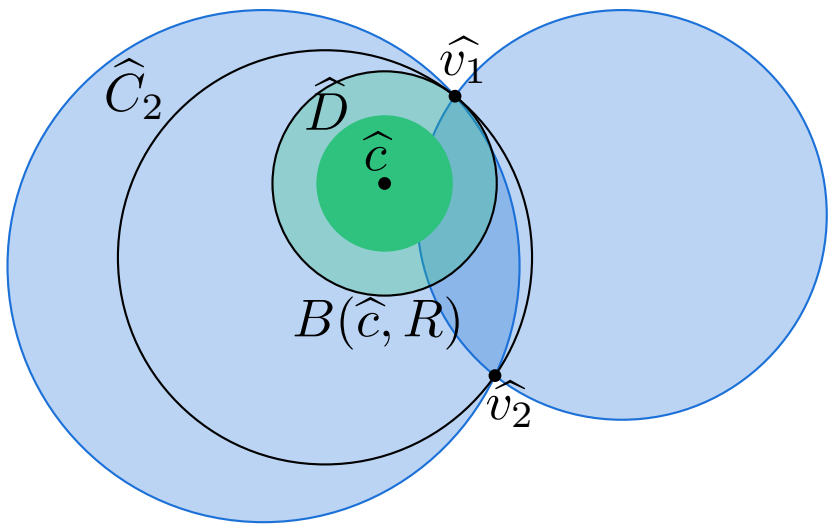}
	\caption{Illustration for the proof of Lemma~\ref{lem:empty disk in two disks}.}
	\label{fig:proof of lem empty disk in two disks}
\end{figure}

\begin{proof}
If $\widehat{D}$ is circumscribed to a triangle or an edge, the result is trivial. Otherwise, let $(\widehat{c}, r)$ be the center and radius of $\widehat{D}$. We can increase the radius $r$ to $R$ such that the border of the open ball $B(\widehat{c},R)$ contains a vertex $\widehat{v_1}$ of $\tri$, see Figure~\ref{fig:proof of lem empty disk in two disks}. Consider the pencil of circles that are internally tangent to $\partial B(\widehat{c},R)$ at $\widehat{v_1}$, and let $\widehat{C_2}$ be the greatest circle such that its associated disk $\widehat{D_2}$ is empty. In particular $\widehat{C_2}$ passes though another vertex $\widehat{v_2}$ of $\tri$, since $\widehat{D_2}$ is empty the edge $(\widehat{v_1}, \widehat{v_2})$ belongs to $\tri$, and then $\widehat{D_2}$ is included in the union of the two circumdisks of the two triangles adjacent to $(\widehat{v_1}, \widehat{v_2})$. The result follows since $\widehat{D_1} \subset B(\widehat{c},R) \subset \widehat{D_2}$.
\end{proof}

\begin{corollary}\label{coro lift dans fmd+}
Let $\tri'$ be a Delaunay triangulation that is a refinement of $\tri$, and $\widehat{D'}$ a circumdisk of a triangle in $\widehat{\tri'}$, then there exists at least one translate of $\widehat{D'}$ that is included in $\idev{F}^+$.
\end{corollary}

\begin{proof}
Since $\widehat{D'}$ is empty, it is $\tri$-empty. By Lemma~\ref{lem:empty disk in two disks}, $\widehat{D'}$ is included in the union of the circumdisks of two triangles sharing a common edge $\widehat{e}$. Consider the möbius transformation $m$ that maps $\widehat{e}$ to one of its translate in $\idev{F}$, therefore $m(\widehat{D'})$ is included in $\idev{F}^+$.
\end{proof}

\subsection{Density and refinement of the triangulation}\label{subsec:Density and refinement}
 We refine $\tri\) according to the following procedure.
For each triangle $T\) of $\tri\), we consider the translates of its circumdisk in $\widehat{\mathbb{C}}\) (we can choose the developing map to avoid $\infty$ and obtain access to the metric of $\mathbb{C}$), and we choose the largest one contained in $\idev{F}^+\); we denote it by $\widehat{D}\). Such a disk exists by Corollary~\ref{coro lift dans fmd+}, which guarantees that at least one translate of the circumdisk of $T\) is contained in $\idev{F}^+\). Moreover, since the action of the holonomy group on the image of the developing map is properly discontinuous, there are only finitely many translates of $\widehat{D}\) in $\idev{F}^+\), so the choice of the largest one is well-defined.

We then subdivide $T\) by inserting the point whose developed image is the circumcenter of $\widehat{D}\). After performing these insertions for all triangles of $\tri\), the resulting triangulation is not necessarily Delaunay. We therefore restore the Delaunay property using the flip algorithm, which terminates by Corollary~\ref{prop flip algo is good DL}. This yields a new good Delaunay triangulation, to which the same procedure can be applied again.
We also prove in Section~\ref{sec:after-insertion} that the insertion process still encodes the discrete $\CP$-structure. In particular, it maintains the same developing map and thus the same $\CP$-structure.
\subparagraph*{}
Starting from $\tri_0 := \tri\), we apply this refinement procedure iteratively to obtain a sequence of triangulations $\tri_0, \tri_1, \tri_2, \ldots\), where each $\tri_{n+1}\) is a refinement of $\tri_n\). Moreover, each triangulation can be anchored so that the discrete developing map of $\tri_{n+1}\) extends that of $\tri_n\), i.e.\ the two maps agree on the vertices of $\tri_n\).

The remainder of this section is devoted to proving that the resulting sequence of triangulations becomes dense in the following sense: for every open ball in $\widehat{S}\), there exists an integer $n\) such that $\widehat{\tri_n}\) has a vertex in it.

\begin{proposition}\label{prop du futur}
Let $\varepsilon > 0$. There exists an integer $n$ such that, for every $m \geq n$, the circumdisk of each triangle of $\widehat{\tri_m}$ that is contained in $\idev{F}^+$ has radius smaller than $\varepsilon$.
\end{proposition}

\begin{proof}
Let us recursively define an increasing sequence of sets of points in $\idev{F}^+$ starting with $l_0 := \emptyset$. At the $n$-th refinement step, if the procedure inserts the circumcenters $c_0,\ldots,c_l$ of disks with radius greater than $\varepsilon$, we set $l_{n+1} = l_n \cup \{ c_0, \ldots, c_l \}$, and $l_{n+1} = l_n$ otherwise.
By construction, any two distinct points in $l_n$ are at distance at least $\varepsilon$ from each other.
\\
Since $\tri$ is a good Delaunay triangulation, $\idev{F}^+$ has finite area. Consequently, the cardinalities of the sets $l_n$ are uniformly bounded. Since the sequence $(l_n)_{n \geq 0}$ is increasing, it follows that: there exists an integer $N$ such that $l_n = l_N$ for all $n \geq N$.
\\
In particular, for every $m \geq N$, the circumdisk of every triangle of $\widehat{\tri_m}$ that is contained in $\idev{F}^+$ has radius smaller than $\varepsilon$. Otherwise, the $(m+1)$-st refinement step would insert a new circumcenter in $l_m$, contradicting the stabilization of $(l_n)_{n \geq 0}$.
\end{proof}

\begin{theorem}
Let $\widehat{x} \in \widehat{\S}$ and $\varepsilon > 0$, then there exists an integer $N$ such that $\tri_N$ has a vertex in $B( \widehat{x}, \varepsilon )$.
\end{theorem}

\begin{proof}
Let $m_1,\ldots,m_k$ be the Möbius transformations ok $\klein$ such that $m_i(\widehat{x}) \in \idev{F}^+$ for $i=1,\ldots,k$. Let $\varepsilon_m$ denote the smallest radius among the disks $m_i(B(\widehat{x},\varepsilon))$, for $i=1,\ldots,k$. By Proposition~\ref{prop du futur}, there exists an integer $N_\varepsilon$ such that the circumdisks of the triangles of $\widehat{\tri_{N_\varepsilon}}$ that are contained in $\idev{F}^+$ have radius smaller than $\varepsilon_m/2$.
By Corollary~\ref{coro lift dans fmd+}, every empty circumdisk of $\widehat{\tri_{N_\varepsilon}}$ has at least one translate contained in $\idev{F}^+$. Hence, one of the points $(m_i(\widehat{x}))_{i=1,\ldots,k}$ belongs to one of these translates, whose radius is smaller than $\varepsilon_m/2$. Therefore, there exist $i_0 \in {1,\ldots,k}$ and a vertex $\widehat{v}$ of $\widehat{\tri_{N_\varepsilon}}$ such that the distance between $\widehat{v}$ and $m_{i_0}(\widehat{x})$ is at most $\varepsilon_m$. In particular, $\widehat{v} \in m_{i_0}(B(\widehat{x},\varepsilon))$, and hence $m_{i_0}^{-1}(\widehat{v}) \in B(\widehat{x},\varepsilon)$.
\end{proof}

From the previous theorem, we deduce the following:
\begin{theorem}\label{thm:Refinement Density}
The vertices of the successive refinements $(\widehat{\tri_n})_{n \geq 0}$ form a dense subset of $\widehat{\S}$.
\end{theorem}


\subsection{Experiments}\label{subsec:experiments}

We generated quasi-fuchsian structures on genus 2 surfaces by perturbing a hyperbolic surface given by an octogonal polygonal domain using the data structure of the \textsc{CGAL} package \emph{2D Triangulations on Hyperbolic Surfaces}~\cite{cgal:ddpt-thss-26b}.

One would like the refinement to be an intrinsic method, that is independent of the choice of a developing map or a fundamental domain. However, the refinement strategy of Section~\ref{subsec:Density and refinement} is not: it fixes a developing map and a fundamental domain. It was necessary in order to use a metric and prove the density statement, but this refinement method is not projectively invariant, and therefore not intrinsic.That is why we propose another strategy which is projectively invariant, but for which we are unable to prove a density statement like  Theorem~\ref{thm:Refinement Density}. For this alternative strategy, in a triangle $T$ of $\tri$, we insert a point $p$ such that one of its representative point $\widehat{p} \in \CP$ is a center of $\widehat{T}$ which is Möbius-invariant and is contained in the circumdisk of $\widehat{T}$.A perfect candidate is the \emph{first isodynamic point} of $\widehat{T}$, denoted $X_{15}$ following the numbering in the Encyclopedia of Triangle Centers~\cite{KimberlingETC}.
\\
For a triangle $ABC$, it is well known that the set of points $X$ such that $\frac{XB}{XC} = \frac{AB}{AC}$ is a circle, called the $A$-Apollonius circle of $ABC$. In particular, the $A$-Apollonius circle passes through the point at infinity (i.e. is a line) if and only if $AB = AC$. Moreover, the $A$-, $B$-, and $C$-Apollonius circles are each orthogonal to the circumcircle of $ABC$, and they meet at only two points. The one which is contained in the circumdisk of $ABC$ is the first isodynamic point. Since Möbius transformations preserve circles, it follows that the first isodynamic point is Möbius invariant. Moreover, the properties of the first isodynamic point~\cite{Rabinowitz21} imply that at the insertion step, the edge cross-ratios of $AX_{15}, BX_{15}, CX_{15}$ are $-e^{2i\pi / 3}$.

\begin{figure}[!ht]
	\centering
	\includegraphics[scale=0.9, page=13]{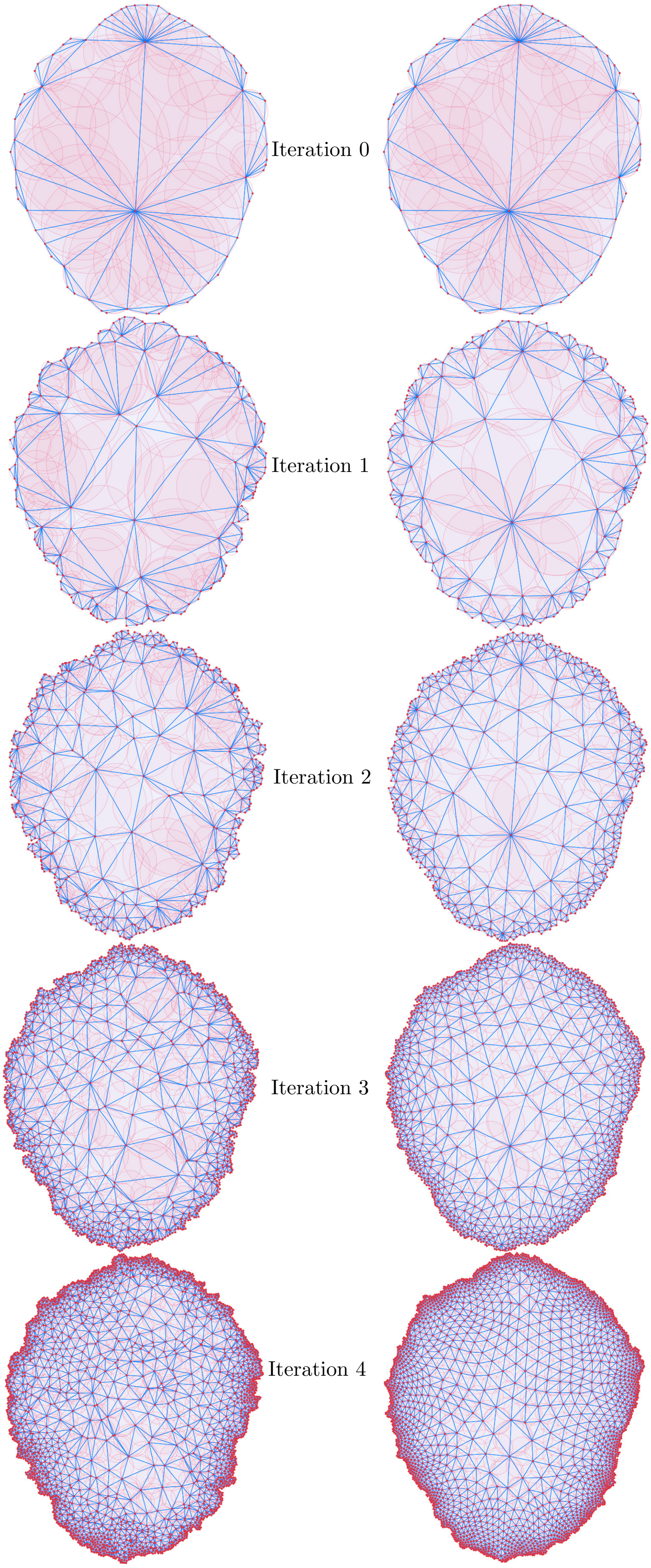}
	\caption{Comparison of the refinement results obtained using circumcenter insertion (left) and first isodynamic point insertion (right), starting from the same input.}
	\label{fig:refinement algo}
\end{figure}

\begin{figure}[!ht]
	\centering
	\includegraphics[scale=1, page=15]{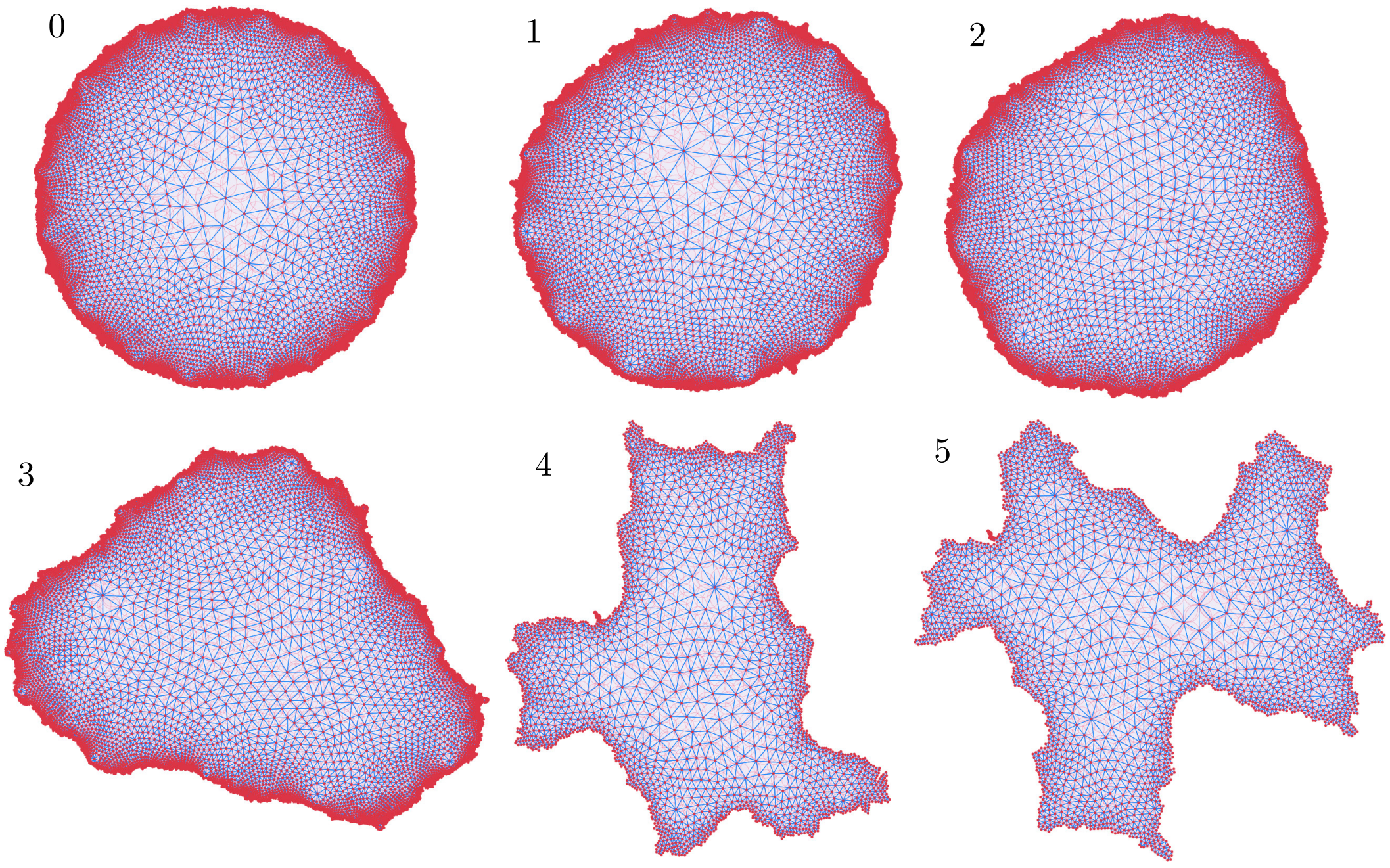}
	\caption{Second refinement strategy: five iterations for images $0$–$3$ and four iterations for images $4$–$5$. The different quasi-Fuchsian structures are obtained by progressively perturbing the same Hyperbolic/Fuchsian structure (image $0$).}
	\label{fig:florilege}
\end{figure}

\subparagraph*{} Figures~\ref{fig:refinement algo} illustrates several iterations of circumcenters and first isodynamic points insertions on a same surface as described in Section~\ref{subsec:Density and refinement} and above.
The second approach, based on isodynamic points, is intrinsic and appears to yield a uniform distribution of vertices, with triangles that are closer to equilateral (Figure~\ref{fig:florilege}). However, this observation remains conjectural.

\begin{figure}[!ht]
	\centering
	\includegraphics[scale=0.8, page=16]{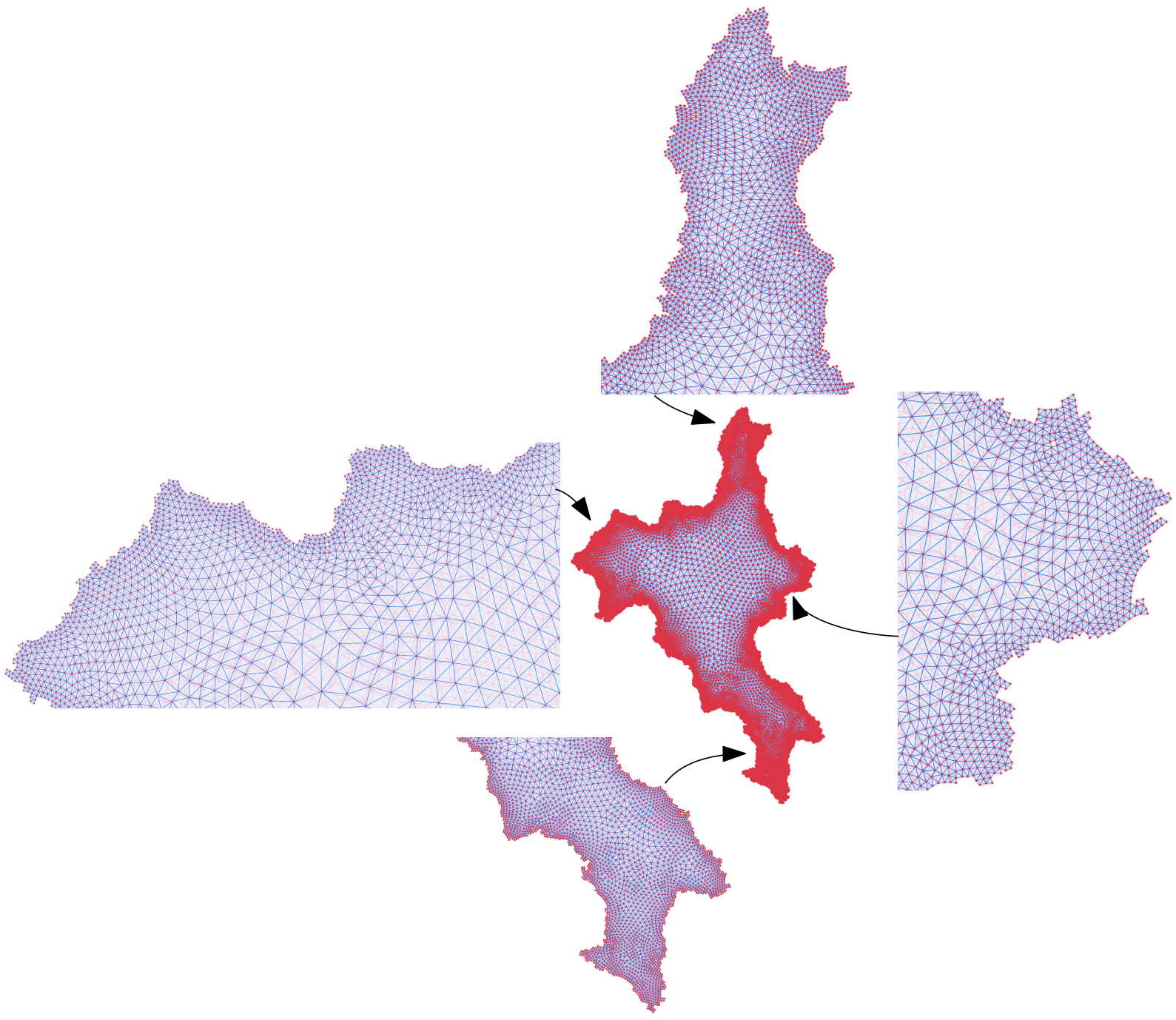}
	\caption{Second refinement strategy: five iterations on the central structure, with close-up views of selected regions.}
	\label{fig:italia}
\end{figure}

\nolinenumbers
\clearpage
\bibliography{biblio}

\begin{thebibliography}{10}

\bibitem{audin_geometrie_2006}
Michèle Audin.
\newblock {\em Géométrie}.
\newblock Collection Enseignement sup. Mathématiques. {EDP} Sciences.

\bibitem{bowers2004uniformizing}
Philip~L Bowers and Kenneth Stephenson.
\newblock {\em Uniformizing dessins and Belyi maps via circle packing}, volume
  170.
\newblock American Mathematical Soc., 2004.

\bibitem{singerman}
Robin~P. Bryant and David Singerman.
\newblock Foundations of the theory of maps on surfaces with boundary.
\newblock {\em The Quarterly Journal of Mathematics}, 36(1):17--41, 03 1985.
\newblock \href {https://doi.org/10.1093/qmath/36.1.17}
  {\path{doi:10.1093/qmath/36.1.17}}.

\bibitem{de_berg_computational_2008}
Mark de~Berg, Otfried Cheong, Marc van Kreveld, and Mark Overmars.
\newblock {\em Computational {Geometry}: {Algorithms} and {Applications}}.
\newblock Springer, Berlin, Heidelberg, 2008.
\newblock URL: \url{http://link.springer.com/10.1007/978-3-540-77974-2}, \href
  {https://doi.org/10.1007/978-3-540-77974-2}
  {\path{doi:10.1007/978-3-540-77974-2}}.

\bibitem{ColinMPRI2021}
Eric~Colin de~Verdière.
\newblock Algorithms for embedded graphs, 2021.
\newblock Course notes.
\newblock URL:
  \url{https://monge.univ-mlv.fr/~colinde/cours/all-algo-embedded-graphs.pdf}.

\bibitem{delecroix2026}
Vincent Delecroix, Vincent Despré, Camille Lanuel, Hugo Parlier, and Monique
  Teillaud.
\newblock Computing an e-net of a closed hyperbolic surface, 2026.
\newblock URL: \url{https://arxiv.org/abs/2608.24497}, \href
  {https://arxiv.org/abs/2608.24497} {\path{arXiv:2608.24497}}.

\bibitem{ddkt-2022}
Vincent Despr{\'e}, Lo{\"\i}c Dubois, Benedikt Kolbe, and Monique Teillaud.
\newblock Experimental analysis of delaunay flip algorithms on genus two
  hyperbolic surfaces.
\newblock {\em Preprint}, 2022.
\newblock URL: \url{https://inria.hal.science/hal-03665888v1}.

\bibitem{cgal:ddpt-thss-25b}
Vincent Despr{\'e}, Lo{\"i}c Dubois, Marc Pouget, and Monique Teillaud.
\newblock {2D} triangulations on hyperbolic surfaces.
\newblock In {\em {CGAL} User and Reference Manual}. {CGAL Editorial Board},
  {6.1} edition, 2025.
\newblock URL:
  \url{https://doc.cgal.org/6.1/Manual/packages.html#PkgHyperbolicSurfaceTriangulation2}.

\bibitem{cgal:ddpt-thss-26b}
Vincent Despr{\'e}, Lo{\"i}c Dubois, Marc Pouget, and Monique Teillaud.
\newblock {2D} triangulations on hyperbolic surfaces.
\newblock In {\em {CGAL} User and Reference Manual}. {CGAL Editorial Board},
  {6.2.1} edition, 2026.
\newblock URL:
  \url{https://doc.cgal.org/6.2.1/Manual/packages.html#PkgHyperbolicSurfaceTriangulation2}.

\bibitem{despre_flipping_2020}
Vincent Despré, Jean-Marc Schlenker, and Monique Teillaud.
\newblock Flipping geometric triangulations on hyperbolic surfaces.
\newblock {\em LIPIcs, Volume 164, SoCG 2020}, 164:35:1--35:16, 2020.
\newblock \href {https://doi.org/10.4230/LIPICS.SOCG.2020.35}
  {\path{doi:10.4230/LIPICS.SOCG.2020.35}}.

\bibitem{Dumas2009Complex}
David Dumas.
\newblock Complex projective structures.
\newblock In Athanase Papadopoulos, editor, {\em Handbook of Teichm\"uller
  theory. Vol. II}, volume~13 of {\em IRMA Lectures in Mathematics and
  Theoretical Physics}, pages 455--508. European Mathematical Society (EMS),
  Z\"urich, 2009.
\newblock \href {https://doi.org/10.4171/055-1/13}
  {\path{doi:10.4171/055-1/13}}.

\bibitem{eppstein2002}
David Eppstein.
\newblock Dynamic generators of topologically embedded graphs.
\newblock 2002.
\newblock URL: \url{https://arxiv.org/abs/cs/0207082}, \href
  {https://arxiv.org/abs/cs/0207082} {\path{arXiv:cs/0207082}}.

\bibitem{hatcher}
Allen Hatcher.
\newblock {\em Algebraic topology}.
\newblock Cambridge University Press, 2002.

\bibitem{KimberlingETC}
Clark Kimberling.
\newblock Encyclopedia of triangle centers.
\newblock \url{https://faculty.evansville.edu/ck6/encyclopedia/}.
\newblock Accessed August 7, 2026.

\bibitem{kulkarni1994canonical}
Ravi~S Kulkarni and Ulrich Pinkall.
\newblock A canonical metric for m{\"o}bius structures and its applications.
\newblock {\em Mathematische Zeitschrift}, 216(1):89--129, 1994.

\bibitem{lam_quadratic_2021}
Wai~Yeung Lam.
\newblock Quadratic differentials and circle patterns on complex projective
  tori.
\newblock 25(2):961--997.
\newblock URL: \url{http://arxiv.org/abs/1909.07258}, \href
  {https://doi.org/10.2140/gt.2021.25.961} {\path{doi:10.2140/gt.2021.25.961}}.

\bibitem{lam24_pullbacksymplecticForms}
Wai~Yeung Lam.
\newblock Pullback of symplectic forms to the space of circle patterns, 2024.
\newblock URL: \url{https://arxiv.org/abs/2404.17458}, \href
  {https://arxiv.org/abs/2404.17458} {\path{arXiv:2404.17458}}.

\bibitem{Mohar_Thomassen}
Bojan Mohar and Carsten Thomassen.
\newblock {\em Graphs on Surfaces}.
\newblock Johns Hopkins University Press.

\bibitem{Rabinowitz21}
Stanley Rabinowitz.
\newblock Catalog of properties of the first isodynamic point of a triangle, 03
  2022.
\newblock \href {https://doi.org/10.48550/arXiv.2203.00687}
  {\path{doi:10.48550/arXiv.2203.00687}}.

\bibitem{Thurston_three_dim_97}
William~P. Thurston.
\newblock {\em Three-Dimensional Geometry and Topology, Volume 1: Volume 1}.
\newblock Princeton University Press, 1997.

\bibitem{massey}
S.~Massey William.
\newblock {\em A Basic Course in Algebraic Topology}.
\newblock Graduate Texts in Mathematics. Springer New York, NY.
\newblock \href {https://doi.org/10.1007/978-1-4939-9063-4}
  {\path{doi:10.1007/978-1-4939-9063-4}}.

\end{thebibliography}

\newpage
\appendix

\section{Discrete developing map}\label{app:ddm}

We present a notion of a discrete developing map, to define and construct it and prove that is well-defined, we need to carefully distinguish between points and paths on the surface $\S$, on its universal cover $\tilde{\S}$, and in its representation $\widehat{S}$ on $\CP$. This distinction makes the presentation in this section somewhat more technical.
\\
In the main part of the paper, however, the combinatorial map and discrete $\CP$-structure data structures allow us to compute the discrete developing map algorithmically, without explicitly constructing the universal cover $\tilde{\S}$.

\subsection{Definition}

We can lift, on the universal cover $\tilde{S}$, the anchored structure as $(\tilde{\tri}, \tilde{\zeta}, \tilde{\anchor})$ by choosing a lift $\tilde{T_0}$. We can also define a topological embedding of $T_0$ into $\CP$ respecting $\varphi_0$, we have $\tilde{\varphi_0} := \varphi_0 \circ \proj_{|\tilde{T_0}}$.

We define the discrete developing map, denoted $\dev$, as an extension of $\tilde{\varphi_0}$ to $\tilde{\Gamma}$. We proceed like the (continuous) developing map, it means that we fixed a "base-triangle" and we glue triangles from triangles whose image by the discrete developing map is already known. \\
Let us fix the image of the anchor $\tilde{\anchor}$ by $\tilde{\varphi_0}( \tilde{T_0} ) = \varphi_0(T_0) =: \dev(\tilde{T_0})$ in $\widehat{\C}$, choose a path in the dual graph of $\tilde{\tri}$ from $\tilde{T_0}$ to $\tilde{T}$. For each edge $(\tilde{v_1}, \tilde{v_3})^*$ in the dual path chosen, glue the triangles $\tilde{T_{123}} = \tilde{v_1} \tilde{v_2} \tilde{v_3}$ (whose image by $\dev$ is already computed) with $\tilde{T_{341}} = \tilde{v_3} \tilde{v_4} \tilde{v_1}$ along $(\tilde{v_1}, \tilde{v_3})$ such that
\begin{equation}
	[\dev(\tilde{v_1}), \dev(\tilde{v_3}), \dev(\tilde{v_4}), \dev(\tilde{v_2})] = - \zeta(({v_1},{v_3})).
\end{equation}
\begin{figure}[!ht]
	\centering
	\includegraphics[scale=1, page=5]{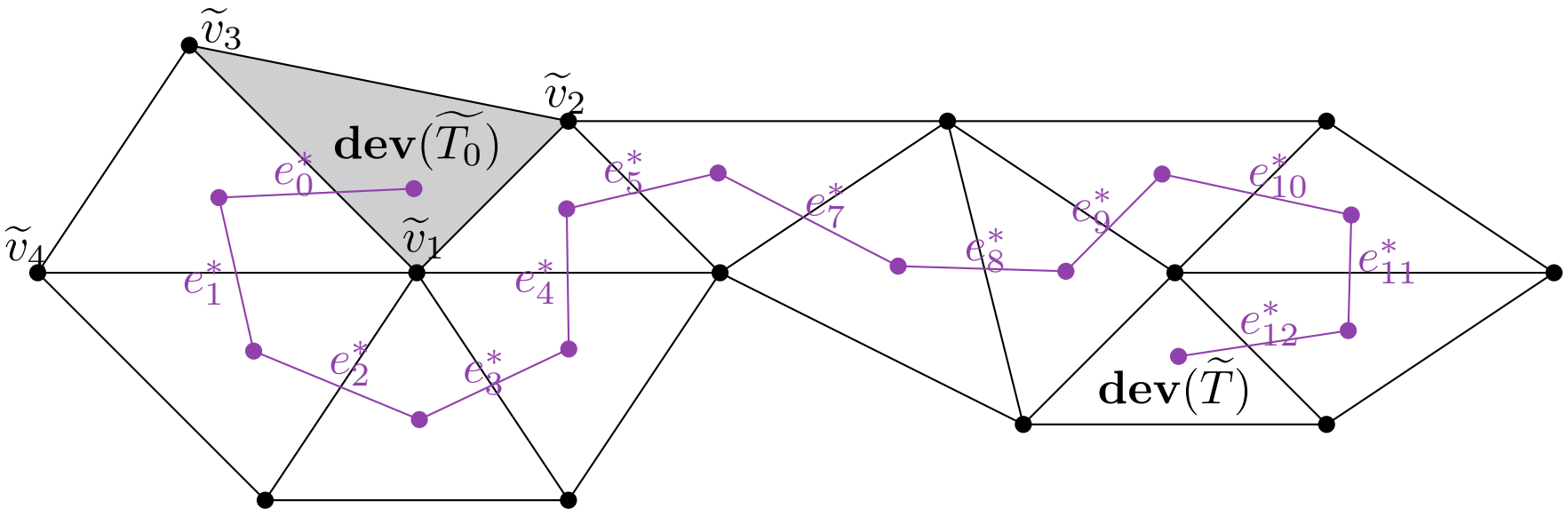}
	\caption{Illustration of the discrete developing map definition by the gluing construction.}
	\label{fig:discr dev map}
\end{figure}
At the end of the path, we define $\dev(\tilde{T})$ as the last triangle glued in $\widehat{\C}$, see Figure~\ref{fig:discr dev map}. 
\\
The resulting application is called the \emph{discrete developing map} and denoted $\dev$. According to this definition, the image of a triangle under $\dev$ seems to depend on the path taken. We now prove this does not dependent on the path taken and, therefore, that $\dev$ is well-defined.

\begin{definition}
	Let $\tilde{l} := \tilde{e_0}^* \cdots\tilde{e_n}^*$ be a path in the dual graph $\tilde{\tri}^*$. An \emph{elementary deformation} of the path $\tilde{l}$ consists of either inserting or deleting a subpath of the form $\tilde{e}^* (\tilde{e}^*)^{-1}$ in $\tilde{l}$, or replacing an edge $\tilde{e_i}^*$ with a facial walk around a face adjacent to $\tilde{e_i}^*$, that is, with a path $\tilde{a_1}^* \cdots \tilde{a_k}^*$ such that the closed path $\tilde{a_1}^* \cdots \tilde{a_k}^*(\tilde{e_i}^*)^{-1}$ forms a boundary loop around a single face of $\tilde{\tri}$.
	\\
	Two paths $\tilde{l_1}, \tilde{l_2}$ in $\tilde{\tri}$ are said to be \emph{homotopic} if they have the same endpoints and if $\tilde{l_1}$ can be deformed into $\tilde{l_2}$ by a finite sequence of elementary deformations.
\end{definition}

It is folklore that the path homotopy in a cellularly embedded graph $\tri$ is equivalent to path homotopy on the underlying surface $\S$, and vice versa. Consequently, we can identify the set of homotopy classes of loops in $\tri$, denoted \emph{$\pi_1(\tri)$}, with the fundamental group $\pi_1(\S)$.

\begin{proposition}\label{prop:dev well defined}
	If $\tilde{l_1}$ and $\tilde{l_2}$ are two homotopic paths from $\tilde{T_0}$ to $\tilde{T}$ in $\tilde{\tri}$, then the image of $\tilde{T}$ under $\dev$ obtained by following $\tilde{l_1}$ or $\tilde{l_2}$ is the same.
\end{proposition}
\begin{proof}
	It is sufficient to prove that the image of $\tilde{T}$ remains unchanged if $\tilde{l_1} := \tilde{e_0}^* \cdots\tilde{e_n}^*$ and $\tilde{l_2}$ differ only by an elementary deformation.
	\\
	Suppose that $\tilde{l_2}$ differs from $\tilde{l_1}$ only by inserting the subpath $\tilde{e}^* (\tilde{e}^*)^{-1}$ in it. Let us write this subpath $\tilde{T_e} \overset{\tilde{e}^*}{\rightarrow} \tilde{T_e'} \overset{(\tilde{e}^*)^{-1}}{\rightarrow} \tilde{T_e''} = \tilde{T_e}$, to prove the result it is sufficient to prove that $\dev(\tilde{T_e}) = \dev(\tilde{T_e''})$. Let us write $\tilde{T_e} = \tilde{A}\tilde{B}\tilde{C}, \tilde{T_e'} = \tilde{A'}\tilde{C'}\tilde{D'}$ and $\tilde{T_e''} = \tilde{A''}\tilde{B''}\tilde{C''}$ and let us prove that $\dev(\tilde{A}) = \dev(\tilde{A''}), \dev(\tilde{B}) = \dev(\tilde{B''}), \dev(\tilde{C}) = \dev(\tilde{C''})$. By the gluing construction, we know that $\dev(\tilde{A}) = \dev(\tilde{A'}), \dev(\tilde{C}) = \dev(\tilde{C'})$ and $\dev(\tilde{A'}) = \dev(\tilde{A''}), \dev(\tilde{C}) = \dev(\tilde{C''})$, then $\dev(\tilde{A}) = \dev(\tilde{A''})$ and $\dev(\tilde{C}) = \dev(\tilde{C''})$. Moreover, $\dev(\tilde{D'})$ and $\dev(\tilde{B''})$ are such that $[\dev( \tilde{A}), \dev( \tilde{C}), \dev( \tilde{D'}), \dev( \tilde{B})] = -\tilde{\zeta}(\tilde{e})$ and $[\dev( \tilde{C'}), \dev( \tilde{A'}), \dev( \tilde{B''}), \dev( \tilde{D'})] = -\tilde{\zeta}(\tilde{e}^{-1}) = -\tilde{\zeta}(\tilde{e})$ respectively. In particular, by the cross ratio properties, we have
	\begin{align*}
		[\dev( \tilde{A}), \dev( \tilde{C}), \dev( \tilde{D'}), \dev( \tilde{B})] &=
		[\dev( \tilde{C'}), \dev( \tilde{A'}), \dev( \tilde{B''}), \dev( \tilde{D'})] \\
		&= [\dev( \tilde{C}), \dev( \tilde{A}), \dev( \tilde{B''}), \dev( \tilde{D'})] \\
		&= [\dev( \tilde{A}), \dev( \tilde{C}), \dev( \tilde{D'}), \dev( \tilde{B''})],
	\end{align*}
	which proves that $\tilde{B} = \tilde{B''}$.
	\\
	Suppose that $\tilde{l_2}$ differs from $\tilde{l_1}$ by applying the second type of elementary deformation. Then, it is sufficient to prove that the closed path traversing the edges of a single face of $\tilde{\tri}$ from $\tilde{T_e}$ to $\tilde{T_e'} = \tilde{T_e}$ is such that $\dev(\tilde{T_e}) = \dev(\tilde{T_e'})$. This last result is exactly proves in~\cite[Lemma 2.3]{lam_quadratic_2021}.
\end{proof}

\begin{corollary}
	The image of a triangle $\tilde{T} \in \tilde{\tri}$ under $\dev$ is independent of the choice of path from $\tilde{T_0}$ to $\tilde{T}$.
\end{corollary}
\begin{proof}
	Since the universal cover is simply connected, two paths in $\tilde{\tri}$ from $\tilde{T_0}$ to $\tilde{T}$ are homotopic paths in $\tilde{\tri}$. By the Propositon~\ref{prop:dev well defined}, the result follows.
\end{proof}

\subsection{Similarity to the continuous developing map.}

	A given triangulated surface $\S = (\devc_S, \holo)$ gives naturally a discrete $\CP$-structure. After anchoring it by selecting a triangle and one of its lifts in the universal cover and considering its image under $\devc_S$, the induced discrete developing map $\dev_\S$ coincides with $\devc_S$ on the lifts triangulation's vertices, up to the action on the left with an element of $\holo(\pi_1(\S))$ which is a subgroup of $\PSL$.

	Conversely, from the discrete developing map $\dev_S$ one can deduce an anchored discrete $\CP$-structure $\zeta$ and construct a triangulated surface $M=(\devc_M, \holo')$ such that $\devc_M$ coincides with $\dev_\S$ on the lifts triangulation's vertices. Note that the resulting surface $M$ is not necessarily homeomorphic to $\S$, unless the cross ratio system of $\zeta$ is Delaunay. In fact, non trivial monodromy around a vertex could be created, see \cite[5.2]{lam_quadratic_2021} for a counter-example.

\begin{proposition}\label{prop: discrete dev unique}
	The discrete developing map is unique up to the action (on the left) with an element of $\PSL$.
\end{proposition}
\begin{proof}
	Assume that the discrete $\CP$-structure is given, then by construction the discrete developing map only depends on the anchor chosen. Let $\dev_1$,$\dev_2$ be the discrete developing maps construct from the anchor $\anchor_1 = (\tilde{T_1}, \tilde{\varphi_1})$, $\anchor_2 = (\tilde{T_2}, \tilde{\varphi_2})$ respectively. As $\PSL$ is $3$-transitive, there exists an unique $\gamma \in \PSL$ mapping the triangles $\dev_1(\tilde{T_1})$ to $\dev_2(\tilde{T_1})$. Let $\tilde{T} \in \tilde{\tri}$, then $\dev_2(\tilde{T})$ is defined by gluing triangles in $\CP$ by following a path from $\tilde{T_2}$ to $\tilde{T}$ in $\tilde{\tri}^*$. As $\dev_2(\tilde{T})$ is independent of the chosen path (Proposition~\ref{prop:dev well defined}), we can chose a particular path passing trough $\tilde{T_1}$. Therefore, $\dev_2(\tilde{T})$ can be construct by the gluing construction from $\dev_2(\tilde{T_1}) = \gamma \cdot \dev_1(\tilde{T_1})$. As each element of $\PSL$ preserves cross-ratios, we deduce that $\dev_2(\tilde{T}) = \gamma \cdot \dev_1(\tilde{T})$ and then $\dev_2 = \gamma \cdot \dev_1$.
\end{proof}

	In our setting, the discrete developing map constructed in this way is particularly convenient to work with. Indeed, any path in $\tri^*$ starting at $T_0$ admits a unique lift to a path in $\tilde{\tri}^*$ starting at $\tilde{T_0}$. Consequently, using a combinatorial map data structure, the discrete developing map can be computed algorithmically without explicitly constructing the universal cover of the surface.

\section{Proofs of Section~\ref{sec4 DL tri on CP1}}\label{ann:proofs sec4}

The following Lemma~\ref{lem:disque vide 1pt} is useful for the proofs below. Although it is a part of the folklore, we prove it here for the sake of completeness.

\begin{lemma}\label{lem:disque vide 1pt}
  Let $\widehat{D}$ be the circumdisk of a triangle
  $\widehat{v_1} \widehat{v_2} \widehat{v_3}$ and $\widehat{w}$ a point in $\widehat{D}$. Then, there exists a disk
  $\widehat{D'}$ contained in $\widehat{D}$ and containing $\widehat{w}$ and $\widehat{v_1}$ {on its boundary}.
\end{lemma}

\begin{figure}[!ht]
	\centering
	\includegraphics[scale=1, page=7]{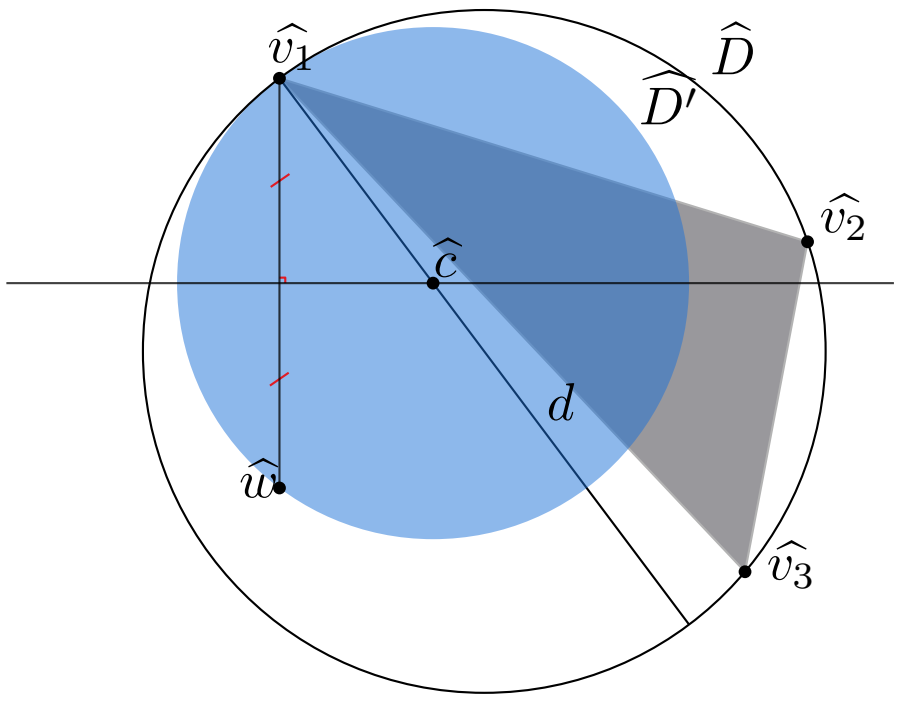}
	\caption{Illustration for the proof of Lemma~\ref{lem:disque vide 1pt}.}
	\label{fig: disque vide}
\end{figure}

\begin{proof}
  Let $d$ be the diameter of $\widehat{D}$ passing through $\widehat{v_1}$. As $\widehat{w}$ is
  contained in $\widehat{D}$, the angle between $[\widehat{v_1},\widehat{w}]$ and $d$ is smaller
  than $\pi /2$. Hence, the perpendicular bisector of $[\widehat{v_1},\widehat{w}]$ intersects $d$
  at a point $\widehat{c}$ as shown in the Figure~\ref{fig: disque vide}. Let
  $\widehat{C}$ be the circle with center $\widehat{c}$ and passing through $\widehat{p_1}$. This
  circle also passes through $\widehat{w}$ and is internally tangent to the boundary of
  the disk $\widehat{D}$ at $\widehat{v_1}$. Thus, the disk $\widehat{D'}$ bounded by
  $\widehat{C}$ is appropriate.
\end{proof}

For the sake of clarity, we denote by {\color{blue}$\widehat{D}_{ijk}$} and {\color{blue}$\widehat{D}_{ijp}$} the circumdisk of the triangles $\widehat{v_i} \widehat{v_j} \widehat{v_k}$ and $\widehat{v_i} \widehat{v_j} \widehat{p}$ respectively. We divide the Proposition~\ref{prop:GP satisfies P1 P2} in two for the sake of clarity.

\begin{unproposition}
The triangulation $\tri_P$ satisfies $(\textnormal{P}_\tri 1)$.
\end{unproposition}
\begin{proof}
Let $\widehat{e}$ be an edge of $\widehat{\tri_P}$ connecting two vertices of $\widehat{\tri}$. The intersection of the circumdisks of the two triangles adjacent to $\widehat{e}$ in $\widehat{\tri_P}$ is contained in the union of the circumdisks of the two triangles adjacent to $\widehat{e}$ in $\widehat{\tri}$.
Since $\tri$ is a Delaunay triangulation, it satisfies $(\textnormal{P}_\tri 1)$, and therefore $\widehat{e}$ satisfies the condition of $(\textnormal{P}_\tri 1)$.

Let $\widehat{e}$ now be an edge of $\widehat{\tri_P}$ connecting a vertex $\widehat{v}$ of $\widehat{\tri}$ to a representative point $\widehat{p}$ of a point $p \in P$. By construction, $\widehat{p}$ is contained into a circumdisk of a triangle $\widehat{T}$ of $\widehat{\tri}$. The intersection of the circumdisks $\widehat{D}_{pvw_1}$ and $\widehat{D}_{pw_2v}$ where $\widehat{w_1}$ and $\widehat{w_2}$ are the vertices of the triangles adjacent to $(\widehat{p}, \widehat{v})$, is contained in the circumdisk of $\widehat{T}$, which is $\tri$-empty since $\tri$ is a Delaunay triangulation.
\end{proof}

\begin{unproposition}
The triangulation $\tri_P$ satisfies $(\textnormal{P}_\tri 2)$.
\end{unproposition}
\begin{proof}
Since $\tri$ is a Delaunay triangulation, it satisfies $(\textnormal{P}_\tri 2)$. Hence, every edges connecting two vertices of $\tri$ is $\tri$-empty.

Let $p \in P$ and $\widehat{p}$ be the associated representative point in $\widehat{\C}$, since there is at most one point of $P$ inserted per face, we can focus our analysis on the three edges and three triangles incident to $\widehat{p}$. The point $\widehat{p}$ lies in the circumdisk of a triangle in $\widehat{\tri}$, denoted $\widehat{v_1} \widehat{v_2} \widehat{v_3}$, which is $\tri$-empty. By Lemma~\ref{lem:disque vide 1pt}, we deduce that the edges $\widehat{p}\widehat{v_1}, \widehat{p}\widehat{v_2}, \widehat{p}\widehat{v_3}$ are $\tri$-empty. Therefore, each edges from $\widehat{p}$ is $\tri$-empty.
\end{proof}

\begin{proof}[Proof of Proposition~\ref{prop P1,2 after DL flip}]
Let $\widehat{v_1} \widehat{v_2} \widehat{v_3}$ and $\widehat{v_2} \widehat{v_1} \widehat{v_4}$ be two adjacent triangles sharing a Delaunay flippable edge $\widehat{e} := \widehat{v_1} \widehat{v_2}$. As $\widehat{e}$ is Delaunay flippable, the circumdisk $\widehat{D}_{123}$ (resp. $\widehat{D}_{214}$) contains the vertex $\widehat{v_4}$ (resp. $\widehat{v_3}$), see Figure~\ref{fig: prop P1,2 after flip}.

To prove that $\tri_f'$ satisfies $(\textnormal{P}_\tri 2)$, it is sufficient to prove that $\widehat{v_3} \widehat{v_4}$ is $\tri$-empty.
Denote by $\widehat{L} := \widehat{D}_{123} \cap \widehat{D}_{214}$ the intersection of these two circumdisks which is $\tri$-empty since $\tri'$ satisfies $(\textnormal{P}_\tri 1)$.
Moreover, $\tri'$ satisfies $(\textnormal{P}_\tri 2)$, then there exists a $\tri$-empty disk $\widehat{D}$ inscribing $\widehat{e}$.
\begin{itemize}
	\item First case: $\widehat{D}$ contains $\widehat{L}$, then there exists a disk inscribing $\widehat{v_3} \widehat{v_4}$ and included in $\widehat{D}$. This disk is therefore $\tri$-empty.
	\item Second case: the circumdisk $\widehat{D}_{123}$ or $\widehat{D}_{214}$ is included in $\widehat{D} \cup \widehat{L}$ which is $\tri$-empty as an union of $\tri$-empty regions. It follows that one of $\widehat{D}_{123}$ or $\widehat{D}_{214}$ is $\tri$-empty, and by Lemma~\ref{lem:disque vide 1pt}, it therefore exists a $\tri$-empty disk inscribing $\widehat{v_3} \widehat{v_4}$.
\end{itemize}
We prove that $\tri_f'$ satisfies $(\textnormal{P}_\tri 1)$ by considering each edges of the quadrilateral $\widehat{v_1} \widehat{v_2} \widehat{v_3} \widehat{v_4}$.
\begin{itemize}
	\item Since $\tri'$ satisfies $(\textnormal{P}_\tri 1)$, the intersection of the circumdisks $\widehat{D}_{123}$ and $\widehat{D}_{214}$ is $\tri$-empty. In particular, it contains the intersection of the circumdisks $\widehat{D}_{342}$ and $\widehat{D}_{314}$ which is therefore $\tri$-empty.
	\item It remains to prove that the edges $(\widehat{v_1}, \widehat{v_4}), (\widehat{v_4}, \widehat{v_2}), (\widehat{v_2}, \widehat{v_3})$, and $(\widehat{v_3}, \widehat{v_1})$ verify the empty condition of $(\textnormal{P}_\tri 1)$. We only prove for the edge $(\widehat{v_1}, \widehat{v_4})$, the other cases are similar.
	\\
	Let $\widehat{v_5}$ be the vertex of the triangle adjacent to $(\widehat{v_1}, \widehat{v_4})$ different from $\widehat{v_3}$. It is sufficient to remark that $\widehat{D}_{143} \cap \widehat{D}_{154}$ is contained in the union of four $\tri$-empty regions: $\widehat{D}_{142} \cap \widehat{D}_{154}$ which is $\tri$-empty since $\tri'$ verifies   $(\textnormal{P}_\tri 1)$; the triangle $(\widehat{v_1}, \widehat{v_5}, \widehat{v_4})$; and the two intersections of the two circumdisks of the adjacent triangles of $(\widehat{v_1}, \widehat{v_5})$ and $(\widehat{v_4}, \widehat{v_5})$ which are $\tri$-empty since $\tri'$ verifies $(\textnormal{P}_\tri 1)$.
\end{itemize}
\end{proof}

\begin{figure}[!ht]
	\centering
	\includegraphics[scale=1, page=8]{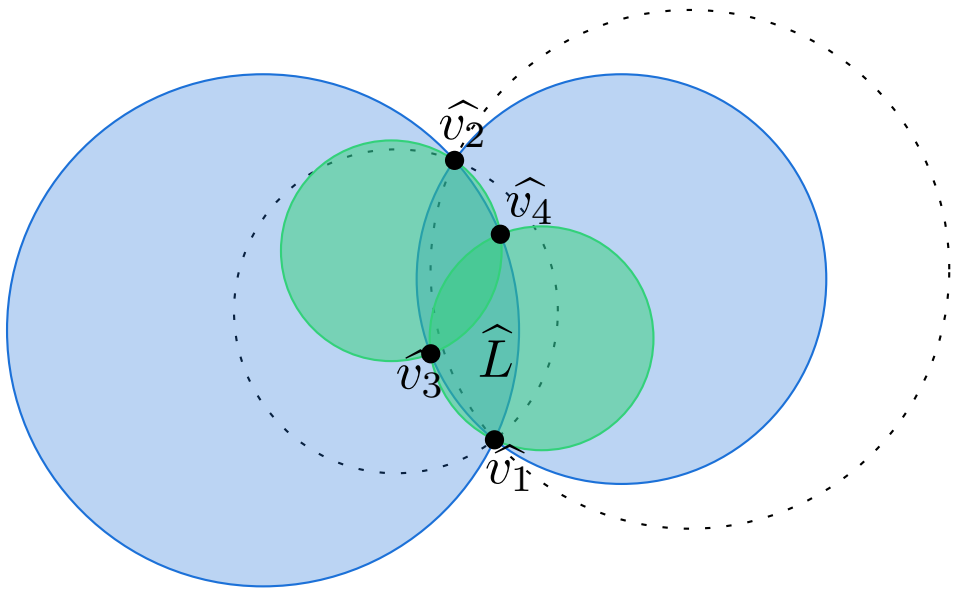}
	\caption{Illustration for the proof of Proposition~\ref{prop P1,2 after DL flip}.}
	\label{fig: prop P1,2 after flip}
\end{figure}

\begin{proof}[Proof of Lemma~\ref{lem:E,F union finite disks}]
For each triangle of $\tri$, choose one of its lifts to the universal cover and consider its image under the discrete developing map. Let $\idev{K}$ be the union of the closed circumdisks of these triangles in $\widehat{\C}$. Since $\tri$ is a good Delaunay triangulation, $\idev{K}$ is a finite union of compact disks and is therefore compact. Moreover, at least one $\klein$-translate of $\idev{K}$ contains $\widehat{p}$. Choose one such translate and denote it by $\idev{K}_0$.
\\
Every circumdisk containing $\widehat{p}$ is a circumdisk of a triangle belonging to a $\klein$-translate of $\idev{K}_0$. Since $\klein$ acts properly discontinuously on the image of $\dev$, only finitely many $\klein$-translates of $\idev{K}_0$ intersect $\idev{K}_0$. Moreover, $\idev{K}_0$ is a finite union of circumdisks, it follows that $\idev{N}(p)$ is a finite union of circumdisks.
\\
The proof for $\idev{N}^+(p)$ is similar, replacing $\idev{K}$ by $\idev{N}(p)\cup\idev{K}$.
\end{proof}

\begin{proof}[Proof of Lemma~\ref{lem:F anneau topologique}]
Let $\widehat{e}$ be a circular arc on the boundary of $\idev{N}(p)$. In particular, $\widehat{e}$ is incident to two triangles $\widehat{T_{in}}$ and $\widehat{T_{out}}$, whose circumdisks contains and does not contain $\widehat{p}$ respectively. The circumdisk of $\widehat{T_{out}}$ contains $\widehat{e}$, and therefore belong to $\idev{N}^+(p)$. This proves the claim.
\end{proof}

\section{Updating the data structure}

\subsection{After a flip}\label{sec:after-flip}
Suppose we flip the edge $AC$ to the edge $BD$ in a quadrilateral $ABCD$ in $\tri$. Let $\zeta$ be a discrete $\CP$-structure and $\zeta_f$ be the updated structure corresponding to the edge cross ratio system after the flip.
The aim of this section is to show that $\zeta_f$ still encodes the same discrete $\CP$-structure.
\\
Each of the operations described in this section takes $O(1)$ time.

\begin{figure}[!ht]
	\centering
	\includegraphics[scale=1, page=10]{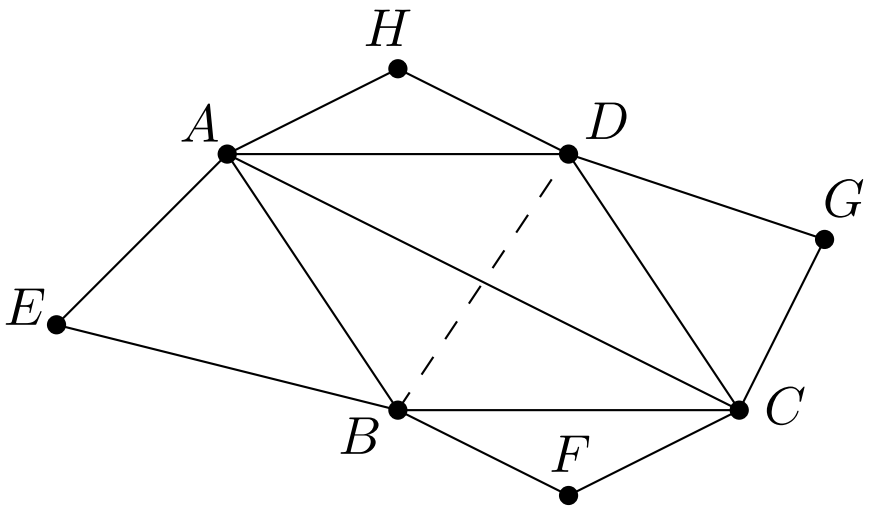}
	\caption{Quadrilateral $ABCD$ and its four adjacent triangles, with vertices $E,F,G,H$. The edge $AC$ is flipped to the edge $BD$.}
	\label{fig flip quadrilateral}
\end{figure}

We first observe that $\zeta_f$ satisfies the branching point condition~(\ref{cdt:branching point}), since the input satisfies this condition and the flip preserves it.
\\
To update the combinatorial map, it suffices to replace the flags containing the edge $AC$ or the faces $ABC,ACD$ with the new incident edge $BD$ or faces $ABD$ and $BCD$.

Then, one decorates the edge $BD$, using the previous edge cross-ratio of $AC$, by associating the complex
 \[ \zeta_f(BD) := -[\widehat{B},\widehat{D},\widehat{A},\widehat{C}] = -[\widehat{A},\widehat{C},\widehat{D},\widehat{B}]^{-1} = \zeta(AC)^{-1}. \]
where $\widehat{A}, \widehat{B}, \widehat{C}, \widehat{D}$ are representative points of $A,B,C,D$ in $\widehat{\tri}$ such that $\widehat{A}\widehat{C}\widehat{D}$ and $\widehat{A}\widehat{B}\widehat{C}$ are two adjacent triangles of $\widehat{\tri}$.

It remains to update the edge cross-ratio of $AB, BC, CD$ and $AD$.  Let $E,F,G$ and $H$ denote the vertices opposite to $AB, BC, CD$, and $DA$, respectively, in the triangles adjacent to $ABCD$, as illustrated in Figure~\ref{fig flip quadrilateral}. Let also $\widehat{E}, \widehat{F}, \widehat{G}$ and $\widehat{H}$ be representative points of $E,F,G,GH$ in $\widehat{\tri}$ such that all the triangles $\widehat{A}\widehat{B}\widehat{C}, \widehat{A}\widehat{C}\widehat{D}, \widehat{A}\widehat{D}\widehat{H}, \widehat{A}\widehat{E}\widehat{B}, \widehat{B}\widehat{F}\widehat{C}, \widehat{C}\widehat{G}\widehat{D}$ are adjacent in $\widehat{\tri}$.
\\
We first consider the edge $AB$, we express $\zeta_f(AB)$ in terms of the original cross ratios system $\zeta$.
\\
By a simple calculation, we have $[\widehat{A},\widehat{B},\widehat{D},\widehat{E}] \cdot [\widehat{A},\widehat{B},\widehat{E},\widehat{C}] = [\widehat{A},\widehat{B},\widehat{D},\widehat{C}]$. Moreover, we have $[\widehat{A},\widehat{B},\widehat{C},\widehat{E}] = [\widehat{A},\widehat{B},\widehat{E},\widehat{C}]^{-1}$ and $[\widehat{A},\widehat{B},\widehat{D},\widehat{C}] = \frac{[\widehat{A},\widehat{C},\widehat{D},\widehat{B}]}{[\widehat{A},\widehat{C},\widehat{D},\widehat{B}] - 1}$. Using similar calculations for the edge $CD$, we deduce that
	\[ [\widehat{A},\widehat{B},\widehat{D},\widehat{E}] = \frac{[\widehat{A},\widehat{B},\widehat{C},\widehat{E}] \cdot [\widehat{A},\widehat{C},\widehat{D},\widehat{B}]}{[\widehat{A},\widehat{C},\widehat{D},\widehat{B}] - 1}, \quad
	 	[\widehat{C},\widehat{D},\widehat{B},\widehat{G}] = \frac{[\widehat{C},\widehat{D},\widehat{A},\widehat{G}] \cdot [\widehat{C},\widehat{A},\widehat{B},\widehat{D}]}{[\widehat{C},\widehat{A},\widehat{B},\widehat{D}] - 1}. \]
In other words
	\[ \zeta_f(AB) = \frac{\zeta(AB) \zeta(AC)}{\zeta(AC) + 1}, \quad
		\zeta_f(CD) = \frac{\zeta(CD) \zeta(AC)}{\zeta(AC) + 1}. \]

We then consider the edge $BC$, we express $\zeta_f(BC)$ in terms of the original cross ratios system $\zeta$.
\\
We have $[\widehat{B},\widehat{C},\widehat{D},\widehat{F}] \cdot [\widehat{B},\widehat{C},\widehat{F},\widehat{A}] = [\widehat{B},\widehat{C},\widehat{D},\widehat{A}]$. Moreover, $[\widehat{B},\widehat{C},\widehat{F},\widehat{A}] = [\widehat{B},\widehat{C},\widehat{A},\widehat{F}]^{-1}$ and $[\widehat{B},\widehat{C},\widehat{D},\widehat{A}] = 1 - [\widehat{A},\widehat{C},\widehat{D},\widehat{B}]$. Using similar calculations for the edge $DA$, we deduce that
	    \[ [\widehat{B},\widehat{C},\widehat{D},\widehat{F}] = [\widehat{B},\widehat{C},\widehat{A},\widehat{F}] \cdot (1 - [\widehat{A},\widehat{C},\widehat{D},\widehat{B}]), \quad
	        [\widehat{D},\widehat{A},\widehat{B},\widehat{H}] = [\widehat{D},\widehat{A},\widehat{C},\widehat{H}] \cdot (1 - [\widehat{C},\widehat{A},\widehat{B},\widehat{D}]). \]
In other words
	\[ \zeta_f(BC) = \zeta(BC) ( 1 + \zeta(AC)), \quad \zeta_f(AD) = \zeta(AD) (1 + \zeta(AC)). \]

Finally, we must verify that the updated edge decorations stills define a discrete $\CP$-structure.
First of all, for every vertex other than $A,B,C,$ and $D$, the decoration on each adjacent edge remains unchanged, and hence the conditions~(\ref{cdt:produit=1}) and~(\ref{cdt:sum of prod=0}) remain satisfied.
\\
It remains to verify the polynomial conditions at $A$, the case $B,C$ and $D$ are analogous.
A straightforward calculation gives
\begin{align*}
    &[\widehat{A},\widehat{B},\widehat{D},\widehat{E}] \cdot [\widehat{A},\widehat{D},\widehat{H},\widehat{B}] = - [\widehat{A},\widehat{B},\widehat{C},\widehat{E}] \cdot [\widehat{A},\widehat{C},\widehat{D},\widehat{B}] \cdot [\widehat{A},\widehat{D},\widehat{H},\widehat{C}], \\
    &[\widehat{A},\widehat{B},\widehat{D},\widehat{E}] - [\widehat{A},\widehat{B},\widehat{D},\widehat{E}] \cdot [\widehat{A},\widehat{D},\widehat{H},\widehat{B}] = [\widehat{A},\widehat{B},\widehat{C},\widehat{E}] - [\widehat{A},\widehat{B},\widehat{C},\widehat{E}] \cdot [\widehat{A},\widehat{C},\widehat{D},\widehat{B}] \\
    &\hspace*{7cm} + [\widehat{A},\widehat{B},\widehat{C},\widehat{E}] \cdot [\widehat{A},\widehat{C},\widehat{D},\widehat{B}] \cdot [\widehat{A},\widehat{D},\widehat{H},\widehat{C}].
\end{align*}
It is equivalent to
\begin{align*}
	&\zeta(AB) \zeta(AD) = \zeta_f(AB) \zeta_f(AC) \zeta_f(AD), \\
	&\zeta(AB) + \zeta(AB) \zeta(AD) = \zeta_f(AB) + \zeta_f(AB) \zeta_f(AC) + \zeta_f(AB) \zeta_f(AC) \zeta_f(AD).
\end{align*}
From which we conclude that the conditions~(\ref{cdt:produit=1}) and~(\ref{cdt:sum of prod=0}) are satisfied at $A$.

Since we maintain a discrete $\CP$-structure and have the same developing map, we therefore preserve the same $\CP$-structure.

\subsection{After an insertion}\label{sec:after-insertion}

Suppose we refine a triangulation $\tri$ with the procedure described in Section~\ref{subsec:Density and refinement} or~\ref{subsec:experiments}. Let $\zeta$ be a discrete $\CP$-structure and $\zeta_r$ be the updated structure corresponding to the edge cross ratio system after the insertions. The aim of this section is to show that $\zeta_r$ still encodes a discrete $\CP$-structure.
\\
Each of the operations described in this section takes $O(1)$ time.

\begin{figure}[!ht]
	\centering
	\includegraphics[scale=1, page=6]{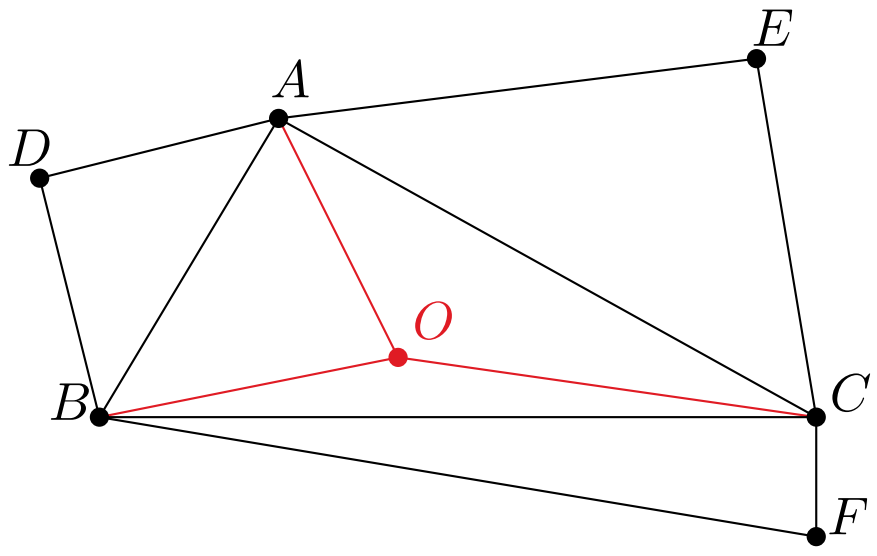}
	\caption{Triangle $ABC$ and its three adjacent triangles, with vertices $D,E,F$.}
	\label{fig:refinement triangle}
\end{figure}

We first observe that $\zeta_r$ satisfies the branching point condition~(\ref{cdt:branching point}), as both the input and the inserted points satisfy this condition.
\\
To update the combinatorial map after inserting a point $O$ into a triangle $T$, it suffices to remove $T$, update the flags incident to the face $T$, and add the flags corresponding to the edges $AO$, $BO$, and $CO$.

We decorate the edge $AO, BO, CO$ with the cross-ratio $\zeta_r(OA) = -[\widehat{O}, \widehat{A}, \widehat{B}, \widehat{C}], \zeta_r(OB) = -[\widehat{O}, \widehat{B}, \widehat{C}, \widehat{A}],$ and $ \zeta_r(OC) = -[\widehat{O}, \widehat{C}, \widehat{A}, \widehat{B}]$ respectively, where $\widehat{A}, \widehat{B}, \widehat{C}$ are the vertices of the translate of $\widehat{T}$ which has the largest circumdisk contained in $\idev{F}^+$, and $\widehat{O}$ is its circumcenter.

It remains to update the edge cross-ratio of $AB, BC, AC$. Let $D$, $E$, and $F$ denote the vertices opposite $AB,BC$ and $AC$, respectively, in the triangles adjacent to $ABC$, as illustrated in Figure~\ref{fig:refinement triangle}, and denote by $\widehat{D}, \widehat{E}, \widehat{F}$ their representative in $\widehat{\tri}$.
\\
We first consider the edge $AB$, we express $\zeta_r(B)$ in terms of the cross-ratio system $\zeta$.

By a simple calculation, we have $[\widehat{A},\widehat{B},\widehat{D},\widehat{C}] \cdot [\widehat{A},\widehat{B},\widehat{O},\widehat{D}] = [\widehat{A},\widehat{B},\widehat{O},\widehat{C}]$. Moreover, it is well know that $[\widehat{A},\widehat{B},\widehat{D},\widehat{C}] = [\widehat{A},\widehat{B},\widehat{C},\widehat{D}]^{-1}$ and $[\widehat{A},\widehat{B},\widehat{O},\widehat{C}] = \left( 1 - [\widehat{A},\widehat{O},\widehat{C},\widehat{B}] \right)^{-1}.$
\\
Using similar calculations for the edges $BC$ and $CA$, we deduce that
	\begin{align*}
    &[\widehat{A},\widehat{B},\widehat{O},\widehat{D}] = \frac{[\widehat{A},\widehat{B},\widehat{C},\widehat{D}]}{1 - [\widehat{A},\widehat{O},\widehat{C},\widehat{B}]},
    \qquad [\widehat{B},\widehat{C},\widehat{O},\widehat{F}] = \frac{[\widehat{B},\widehat{C},\widehat{A},\widehat{F}]}{1 - [\widehat{B},\widehat{O},\widehat{A},\widehat{C}]},
    \\ &[\widehat{C},\widehat{A},\widehat{O},\widehat{E}] = \frac{[\widehat{C},\widehat{A},\widehat{B},\widehat{E}]}{1 - [\widehat{C},\widehat{O},\widehat{A},\widehat{B}]}.
    \end{align*}
This is equivalent to
	\begin{align*}
		&\zeta_r(AB) = \frac{\zeta(AB)}{1 + \zeta_r(OA)}, \quad \zeta_r(BC) = \frac{\zeta(BC)}{1 + \zeta_r(OB)},
		\quad \zeta_r(AC) = \frac{\zeta(AC)}{1 + \zeta_r(OC)}.
	\end{align*}

Finally, we must verify that the updated edge cross-ratio $\zeta_r$ stills defines a discrete $\CP$-structure.
\\
A calculation shows that the polynomial conditions~(\ref{cdt:produit=1}) and~(\ref{cdt:sum of prod=0}) are satisfied at $O$.
\\
For every vertex other than $A,B,C,O$, the edge cross-ratio on each adjacent edge remains unchanged, and hence the conditions~(\ref{cdt:produit=1}) and~(\ref{cdt:sum of prod=0}) remain satisfied.
\\
It remains to verify the polynomial conditions at $A$, the case of $B$ and $C$ are analogous. With the above notations (Figure~\ref{fig:refinement triangle}), a straightforward calculation gives
\begin{align*}
    &[\widehat{A},\widehat{B},\widehat{C},\widehat{D}] \cdot [\widehat{A},\widehat{C},\widehat{E},\widehat{B}] = -[\widehat{A},\widehat{B},\widehat{O},\widehat{D}] \cdot [\widehat{A},\widehat{O},\widehat{C},\widehat{B}] \cdot [\widehat{A},\widehat{C},\widehat{E},\widehat{O}], \\
    &[\widehat{A},\widehat{B},\widehat{C},\widehat{D}] - [\widehat{A},\widehat{B},\widehat{C},\widehat{D}] \cdot [\widehat{A},\widehat{C},\widehat{E},\widehat{B}] = [\widehat{A},\widehat{B},\widehat{O},\widehat{D}] - [\widehat{A},\widehat{B},\widehat{O},\widehat{D}] \cdot [\widehat{A},\widehat{O},\widehat{C},\widehat{B}] \\
    &\hspace*{7cm} + [\widehat{A},\widehat{B},\widehat{O},\widehat{D}] \cdot [\widehat{A},\widehat{O},\widehat{C},\widehat{B}] \cdot [\widehat{A},\widehat{C},\widehat{E},\widehat{O}].
\end{align*}
it is equivalent to
	\begin{align*}
	&\zeta(AB) \zeta(AC) = \zeta_r(AB) \zeta_r(OA) \zeta_r(AC)	\\
	&\zeta(AB) + \zeta(AB) \zeta(AC) = \zeta_r(AB) + \zeta_r(AB) \zeta_r(OA) + \zeta_r(AB) \zeta_r(OA) \zeta_r(AC).
	\end{align*}
From which we conclude that the conditions~(\ref{cdt:produit=1}) and~(\ref{cdt:sum of prod=0}) are satisfied at $A$.

Since we maintain a discrete $\CP$-structure and have the same developing map, we therefore preserve the same $\CP$-structure.

\end{document}